\documentclass[11pt]{article}

\usepackage[margin=1in]{geometry}
\usepackage{amsmath,amssymb,amsthm}
\usepackage{bm}
\usepackage{graphicx}
\usepackage{booktabs}
\usepackage{caption}
\usepackage{subcaption}
\usepackage[round]{natbib}
\usepackage{enumitem}
\usepackage{setspace}
\usepackage[colorlinks=true, linkcolor=blue, citecolor=blue, urlcolor=blue]{hyperref}

\newtheorem{theorem}{Theorem}
\newtheorem{lemma}{Lemma}

\theoremstyle{definition}

\theoremstyle{remark}

\newcommand{\E}{\mathbb{E}}
\newcommand{\Prob}{\mathbb{P}}

\newcommand{\ind}{\mathbb{1}}
\newcommand{\thetakl}{\theta_{k,l}}
\newcommand{\Fkl}{F_{k,l}}

\newcommand{\ybar}{\bar{y}}
\newcommand{\dbar}{\bar{d}}

\title{Hidden Network Structure and the Underestimation of Uncertainty in Respondent-Driven Sampling}

\author{%
  Ian E.\ Fellows$^{a,b,}$\thanks{\texttt{ian@fellstat.com}}\\[1.5ex]
  {\normalsize $^{a}$Fellows Statistics, San Diego, CA;}\\
  {\normalsize $^{b}$Division of Global HIV \& TB,}\\
  {\normalsize U.S.\ Centers for Disease Control and Prevention, Atlanta, GA}
}

\date{\today}

\begin{document}

\maketitle

\begin{abstract}
Respondent-driven sampling (RDS) is widely used in the surveillance of
populations without an accessible sampling frame, and no variance estimator for it has been
shown to be well calibrated on empirical networks, in the sense that its
standard errors are on average neither too small nor too large. We
develop two bootstraps for the homophily configuration graph (HCG)
estimator. The first is a parametric bootstrap under the fitted HCG
model; it is calibrated when the model holds and understates
uncertainty on real networks. We identify hidden network structure as
the mechanism, and introduce the latent bottleneck bootstrap, which fits
a latent layer to the excess correlation that hidden structure leaves
along the recruitment tree. On a panel of nine real social networks,
23 network and outcome combinations and 44 outcome cells, with 2{,}000
simulated samples per cell and seven variance methods compared, it is
to our knowledge the first RDS
variance procedure shown to be well calibrated: the median ratio of
estimated to true standard error is 1.00, with 38 of the 44 cells within
10 percent of calibration, where the medians of existing methods proposed in the literature run
from 0.57 to 1.54 and single cells fall to an eighth of the truth. Both
bootstraps are implemented in the open-source R package RDS2.
\end{abstract}


\section{Introduction}

People who inject drugs, women engaged in commercial sex work, men who have sex with men and
migrants often have higher rates of HIV and other infections than the general
population, and infections in these groups affect the wider population as well
\citep{magnani2005}. Understanding these groups is therefore a critical
need for public health researchers and authorities. However, these populations are
often hard to reach, in that researchers do not have access to a traditional sampling
frame from which to construct a probability sample.

Respondent-driven sampling (RDS) \citep{heckathorn1997} was developed for
just this setting and is widely used in HIV biological and behavioral surveillance
\citep{malekinejad2008, gile2010assessment}. A study begins with a small number of
initial participants, the seeds, each of whom is given a limited number of coupons
to pass to members of the population they know. Those who enroll with a coupon
receive coupons of their own, and recruitment continues in waves until the planned number of participants has enrolled. Because the invitation comes from a peer, people who would
decline an approach from a researcher often agree to take part
\citep{heckathorncameron2017}.

The estimates an RDS study produces are put to direct use. RDS is used in HIV surveillance of key
populations by the Centers for Disease Control and Prevention in the United States and in studies
historically supported by the President's Emergency Plan for AIDS Relief abroad \citep{goelsalganik2010}, and the estimates it produces are used to inform
the allocation and design of HIV prevention and treatment services.

Without uncertainty it is impossible to know how much to trust an estimate. Putting too much trust in an estimate 
could result in policy actions chasing statistical noise. Putting too little trust in an estimate risks ignoring real unexpected trends and features in the population
and underutilizing the effort put into surveillance studies. Either way, these errors can have real consequences in terms of people's access to
treatment and prevention.

Inference from an RDS sample requires a model of recruitment. The seeds are chosen by convenience, recruitment follows ties that are not observed, and no participant's probability of inclusion is known. In the estimators of \citet{salganikheckathorn2004} and \citet{volzheckathorn2008}, recruitment is treated as a Markov chain in a large connected population. The successive sampling (SS) estimator of \citet{gile2011} is derived under the case of larger sampling fractions under a configuration graph model of the network and limits to the estimator of \citet{volzheckathorn2008} as the sampling fraction becomes small. 
Similarly, the homophily configuration graph (HCG) estimator of \citet{fellows2019} is derived from a homophily configuration graph model of the network, which is more flexible than the plain configuration graph, and limits to the estimator of  \citet{salganikheckathorn2004} at small sample fractions. Numerous simulation studies have been conducted in real empirical networks showing that these estimators have little bias when the RDS sampling assumptions are met \citep{goelsalganik2010, lu2012, fellows2019, fellows2026estimation}.

Estimating uncertainty on the other hand has proven more difficult than estimating prevalence. There have been a number of sampling variance estimating procedures
proposed, which have had varying degrees of use in the field. These include: 
\begin{enumerate}
\item The Salganik bootstrap \citep{salganik2006}, which resamples a Markov chain over the observed group transitions.
\item The Gile bootstrap \citep{gile2011}, which reconstructs a finite population from the sample and draws each replicate from it by successive sampling, with each recruit's group conditional on their recruiter's. It is the default in the RDS package for R \citep{rdspackage}.
\item The tree bootstrap \citep{baraff2016}, which resamples the observed recruitment tree.
\item The neighborhood bootstrap \citep{yauck2022}, which resamples participants with replacement and forms each replicate from their neighbors in the
     recruitment tree.
\end{enumerate}
However, no method, to our knowledge, has been shown to be well calibrated on empirical networks. On the contrary, \citet{goelsalganik2010, baraff2016, yauck2022} all found that
nominal 95\% intervals cover the truth at below their stated level for all but the tree bootstrap, whose intervals cover the truth above their stated level, approaching 100 percent when sampling is without replacement \citep{baraff2016}, and whose variance estimates are biased upward by more than a factor of two \citep{yauck2022}.

In this paper we aim to close this methodological gap by providing a bootstrap that is well calibrated, in the 
sense that the standard error is neither too small nor too large on average. 
To achieve this, we develop two bootstraps. The first, in
Section~\ref{sec:bootstrap}, is a parametric bootstrap in which replicate samples are drawn
from the fitted HCG network model. This model accounts for the fact that different groups can have
differing average degree (differential activity) and a tendency to form ties more readily within groups rather than
between (homophily). The second bootstrap, the latent bottleneck bootstrap of
Section~\ref{sec:lbb}, models deeper network structure as a latent group attached to each
participant. Its strength is fitted to the excess correlation in the outcome between
participants two and three steps apart in the recruitment tree, and replicates are drawn
from the fitted model. When the data contain no excess correlation, it reduces to the
parametric bootstrap. We evaluate both bootstraps under the HCG model and on a panel of
empirical networks, and compare them with the other proposed bootstrap procedures.

This paper is the second of two. The bootstraps developed here are built on the reversible HCG estimator
and the seed declarations of \citet{fellows2026estimation}, and all of the methods are implemented in
the R package RDS2. In Section~\ref{sec:background}, we establish notation, review the existing
variance procedures and summarize what is needed from the companion paper. In Section~\ref{sec:bootstrap}, we develop the parametric HCG bootstrap, describe the simulation of RDS recruitment, and measure the calibration of the bootstrap under the HCG model, including under declared seed designs. In Section~\ref{sec:lbb}, we examine the effect of hidden network structure on bootstraps built on a Markov model of the outcome, develop the latent bottleneck bootstrap, and compare it with the procedures in field use on a panel of empirical networks. In Section~\ref{sec:discussion}, we discuss the results and the limitations of the methods.

\section{Background}
\label{sec:background}

The population has $N$ members, divided into $m$ groups by the outcome of interest. We write $y_i \in \{1, \ldots, m\}$ for the group of person $i$, $g_k$
for the members of group $k$, $N_k$ for their number and $\ybar_k = N_k / N$ for
the proportion to be estimated. Two people are joined by an edge of the social
network when either could recruit the other, and the degree $d_i$ of person $i$
is their number of edges. An RDS sample of size $n$ consists of the seeds
$\mathcal{S}$ and the recruits $\mathcal{R}$. Each recruit has a single recruiter, and the sample is therefore a set of recruitment trees, one rooted at each seed,
and the wave of a participant is their number of recruitment steps from their seed. For
each participant the data give the group, the reported degree, the recruiter and the
order of entry into the sample. We write $f = n/N$ for the sampling fraction.

We measure the homophily of a network with respect to an outcome on its edge
ends,
$$
H = \frac{p_{\mathrm{same}} - \sum_k s_k^2}{1 - \sum_k s_k^2},
$$
where $p_{\mathrm{same}}$ is the fraction of edges joining two members of the
same group and $s_k$ is the share of the total degree held by members of group $k$. The index takes the value $1$ when all edges lie within groups and $0$ under
proportional mixing, and it is negative when ties between groups exceed
proportional mixing. It is the assortativity coefficient of \citet{newman2003}
for a categorical attribute, the network form of the index of
\citet{coleman1958}, and we refer to it as the Coleman homophily of the outcome.
It is computed on the outcome as analyzed, after any coarsening of its levels.

The estimators considered in this paper have the ratio form
$$
\hat y_k = \frac{\sum_{i} w_i\, I(y_i = k)}{\sum_{i} w_i},
$$
where $I$ is the indicator function and the sums run over the sampled participants,
or over the recruits alone in the seed-excluded form of
\citet{fellows2026estimation}, in which seeds count only as recruiters. The
estimators differ in their weights. The RDS-II estimator of
\citet{volzheckathorn2008} takes $w_i = 1/d_i$. The SS estimator of
\citet{gile2011} takes $w_i$ to be the reciprocal of the inclusion probability
under successive sampling, the without-replacement draw of units in proportion
to their degree. The HCG estimator takes the weights implied by the fitted HCG
model, summarized in Section~\ref{sec:hcg}.

The quantity to be estimated by a variance procedure is the sampling
variability of $\hat y_k$. Its true standard error, $\mathrm{se}_{true}$, is the
standard deviation of $\hat y_k$ over repeated samples drawn by the same design
from the same population. A variance procedure returns an estimate
$\widehat{\mathrm{se}}$ from each sample, and we call the procedure calibrated
when $\E(\widehat{\mathrm{se}}) / \mathrm{se}_{true} = 1$. We report this ratio
throughout, estimated by simulation as the mean of $\widehat{\mathrm{se}}$ over
the simulated samples divided by the standard deviation of $\hat y_k$ over the
same samples. A ratio below one means that the uncertainty is understated, and
when the estimator has little bias, intervals built on it cover the truth less
often than their nominal level.

A common practice in the field, though not recommended by statisticians, is to treat the weights as those of a single-stage design and
to disregard the recruitment structure. For the ratio estimator this gives the
linearization variance \citep{binder1983}
$$
\hat V^{\mathrm{cl}}(\hat y_k) = \left(1 - \frac{n}{N}\right) \frac{n}{n-1}\,
\frac{\sum_i w_i^2 \{I(y_i = k) - \hat y_k\}^2}{\left(\sum_i w_i\right)^2},
$$
which is the variance standard survey software reports when given the RDS
weights as sampling weights. Unequal weights enter through the numerator and sampling without replacement through the first factor, and the sampled participants are treated as independent. We refer to it as the classical variance.

In the bootstrap of \citet{salganik2006}, the groups of successive participants are modeled as a first-order Markov chain, with transition probabilities between groups estimated from the observed recruitments. Each
replicate begins with one participant drawn at random from the sample. The group of
each later participant is drawn from the estimated transition probabilities given
the group of the previous participant, and their degree is drawn from the degrees
observed in that group, until the replicate has $n$ participants. A replicate is
therefore a single chain of $n$ recruitment steps from one seed. The observed sample is a set of trees rooted at several seeds and is typically a few waves deep.

The SS bootstrap of \citet{gile2011} is designed for the SS estimator and allows for
samples that are a large share of the population. A population of
size $N$ is reconstructed from the sample, with its composition by group and
degree set by the successive sampling inclusion probabilities and its mixing
between groups estimated from the observed recruitments. Replicates are drawn
from this population by successive sampling. Seeds are drawn with probability
proportional to degree, the number of recruits of each recruiter is drawn from
the observed numbers, the group of each recruit is drawn given the group of their
recruiter, and the recruit is drawn within that group with probability
proportional to degree and removed from the population.

The tree bootstrap of \citet{baraff2016} resamples the observed trees. The
seeds are resampled with replacement, the recruits of each resampled participant
are resampled with replacement from that participant's observed recruits, and the
process continues wave by wave until no recruits remain. Each resampled participant has their observed group and degree. No model for the outcome is needed, and any estimator can be computed on the replicates.

The neighborhood bootstrap of \citet{yauck2022} draws participants from the sample
with replacement, their number being $n$ divided by the mean number of
neighbors in the recruitment tree, and forms each replicate by pooling the tree
neighbors of the drawn participants. The RDS-II estimator is computed on the pooled
participants, who have no recruitment structure of their own.

The procedures differ in which features of the design are represented. None of the recruitment structure enters the classical variance. In the Salganik bootstrap, the dependence between participants is that of a first-order chain on the outcome along a single path. The replicates of the SS bootstrap include the finite population, the branching of recruitment and the dependence between the group of a recruiter and the group of their recruit, and those of the neighborhood bootstrap include the dependence between tree neighbors. The replicates of the tree bootstrap are resampled from the observed trees themselves. The new bootstraps developed in this paper are built on
the HCG estimator and on the seed designs of \citet{fellows2026estimation},
which we summarize next.

\subsection{The Homophily Configuration Graph Estimator}
\label{sec:hcg}

The homophily configuration graph (HCG) of \citet{fellows2019} is a random
network with given degrees and given mixing between groups. Each person receives
as many edge ends as their degree, each edge end of a member of group $k$ is
assigned to group $l$ with probability $\thetakl$, and the edge ends of group
$k$ assigned to $l$ are paired at random with those of group $l$ assigned to
$k$. The flow $\Fkl = N_k \dbar_k \thetakl$, where $\dbar_k$ is the mean degree of group $k$, is the expected number of group $k$'s edge ends that are paired with group $l$. Each
tie between two groups is counted once from each side, and the flow matrix $F$
is therefore symmetric.

In the reversible HCG estimator of \citet{fellows2026estimation}, the likelihood of the recruitment sequence is parameterized by the symmetric flow, from which
$$
\thetakl = \frac{\Fkl}{f_k}, \qquad \ybar_l \propto \frac{f_l}{\dbar_l},
$$
with $f_k = \sum_l \Fkl$. In the finite-population branch, the likelihood includes the depletion of each group's edge ends as participants are sampled,
and the estimate alternates between a successive sampling estimate of each
group's mean degree and maximization of the likelihood over $F$ until the proportions converge.
Within each group, a participant is weighted by the reciprocal of their successive
sampling inclusion probability in a group of size $N \hat y_k$, and the weights
are scaled to sum to $N \hat y_k$ over the group.
\label{sec:hcg-small}
When the sample is a small fraction of the population, the depletion factors in the likelihood tend to one, the weights
within each group become proportional to $1/d_i$, and the likelihood reduces to
that of a reversible Markov chain on the groups. This small-fraction branch has
a unique maximizer when one exists, and with two groups it is the estimator of
\citet{salganikheckathorn2004}. The model, both branches and their computation
are developed in \citet{fellows2026estimation}.

\subsection{Seed Designs}
\label{sec:seed-hcg}

In most RDS studies the seeds are chosen by convenience, and the estimators condition on them. A seed's group and degree enter the HCG likelihood only
through the recruitments they made and the edge ends they remove from the pool.
Some designs select the seeds with known relative probabilities, for example by
drawing them at random from the participants of an earlier survey
\citep{rudolph2024} or from a national survey \citep{middleton2022}, or by a
second sampling method as in starfish sampling \citep{raymond2019starfish}.
\citet{fellows2026estimation} extended the SS and HCG estimators to such
declared designs, in particular simple random sampling (SRS) of the seeds and
selection with probability proportional to degree (PPD).

Under a declared design, each seed is given a weight $w_i$ inversely proportional to their probability of selection, and the weights are scaled to total the effective sample size of the seeds, which may be taken, for example, from the formula of \citet{kish1965},
$$
n_{\mathrm{eff}} = \frac{\left(\sum_{i \in \mathcal{S}} w_i\right)^2}
                        {\sum_{i \in \mathcal{S}} w_i^2}.
$$
A weighted multinomial factor for the seeds, $\sum_k W_k \log \ybar_k$, where $W_k$ is the total weight of the seeds in group $k$, is then added to the HCG likelihood, and the weight of each participant is computed from both their probability of selection as a seed and their probability of recruitment from the population that remains. With convenience seeds all $W_k$ are zero and the estimator is that of
Section~\ref{sec:hcg}.

In simulations of samples of $n = 360$ from a population of 10{,}000 with groups of 6{,}000 and 4{,}000, the bias of the HCG estimator was below $0.003$ in absolute value with and without the declaration of a PPD seed design, and declaring the design reduced its standard deviation by 6 to
8 percent with 20 seeds and by 26 to 30 percent with 90 seeds, a quarter of the sample \citep{fellows2026estimation}. In the bootstrap of Section~\ref{sec:bootstrap},
the seeds of each replicate are redrawn according to the declared design.

\section{The Parametric HCG Bootstrap} \label{sec:bootstrap}

The HCG model that motivates the estimator also gives a parametric bootstrap. Each of $B$ replicates is drawn from the fitted model, which includes the group-specific degree distributions and the homophily, and the estimator is refit to each. For every group $l$ the fit supplies a population degree
table $\hat K^{(l)}_d$, the estimate's weights aggregated over the
observed degrees and scaled so that $\sum_d \hat K^{(l)}_d = \hat y_l
N$; the table therefore contains $\hat y_l N \dbar_l$ edge ends, where
$\dbar_l$ is its mean degree. Draws deplete the table, and we write
$\tilde K^{(l)}_d$ for its state at any point in the construction of a
replicate. In every replicate the observed recruitment tree is held fixed, with each participant slot and its recruiter retained, and the group and degree of each slot are redrawn:
\begin{enumerate}
\item The seed slots are filled. When the seeds were treated as a convenience sample in the fit, the slots are resampled uniformly with
  replacement from the observed seed pairs, each group drawn together with its degree. Under a declared seed design the slots are redrawn
  as described below. Either way each filled slot depletes its group's
  table by one member at the drawn degree.
\item The tree is walked in recruitment order. A recruit whose
  recruiter was assigned group $k$ is assigned a group drawn with
  probabilities proportional to $\hat\theta_{k,l}$ scaled by the
  fraction of group $l$'s edge ends not yet attached to drawn
  participants,
  $$
  \Prob(\text{group } l) \;\propto\; \hat\theta_{k,l}\,
  \frac{\sum_d \tilde K^{(l)}_d\, d}{\hat y_l N \dbar_l} .
  $$
\item The recruit's degree is a size-biased draw from the remaining
  members of their group's table,
  $$
  \Prob(\text{degree } d) \;\propto\; \tilde K^{(l)}_d\, d ,
  $$
  after which $\tilde K^{(l)}_d$ falls by one.
\end{enumerate}
Each completed replicate is an RDS dataset, and any estimator, the SS estimator included, can be computed on it. The reported standard error is the standard deviation of the $B$
replicate estimates. A confidence interval can be constructed using
either the percentiles of the replicate estimate distribution or a normal approximation, the estimate plus or minus 1.96 replicate standard deviations.
An estimated design
effect can also be calculated, defined as the bootstrap variance over the variance of a simple random sample of the same size,
$\hat y_k (1 - \hat y_k)/n$ scaled by $1 - n/N$ when the population
size is known.

In the small sample fraction limit the depletion factor of step 2
tends to one and the tables of step 3 no longer deplete, and the walk therefore reduces to independent Markov steps on $\hat\theta$ along the fixed tree. The generator thus corresponds to the small-fraction branch of the estimator in the same way that its finite-population form corresponds to the finite-population branch (Section~\ref{sec:hcg}).

The bootstrap is not defined for some near-degenerate fits. A group that was sampled but
never recruited into from another group has a prevalence the
recruitment structure does not identify, and a group whose members
recruited only within the group has a fitted flow at or near its feasibility boundary. In either case the replicate spread would be an
artifact of the fit, and no interval is produced.

Under a declared seed design
the seeds are a sample drawn from the population with known relative probabilities, and the seeds of each replicate are redrawn. The redraw
resamples the same observed seed tuples, now each a group, degree and
design weight, with probabilities $p_i$ tilted so that the resampled
weighted tally reproduces the fitted proportions:
$$
\frac{\sum_{i \in \mathcal{S}} p_i\, w_i\, \ind\{y_i = k\}}
     {\sum_{i \in \mathcal{S}} p_i\, w_i} \;=\; \hat y_k
\qquad \text{for all } k .
$$
Among exponential tilts of the equal-probability resample, $p_i
\propto \exp\{\eta^\top x_i\}$ with $x_{i,k} = w_i (\ind\{y_i = k\} -
\hat y_k)$, the calibrated member is unique whenever $\hat y$ lies
inside the hull of the observed tuples, and Newton's method on a
strictly convex dual finds it \citep{hallpresnell1999}. Exponential tilting is required because
resampling the tuples with equal
probabilities instead would center the resampled seeds at the observed
seed mean rather than at the model-estimated mean. The seeds' information already enters every replicate through the fitted flow and the tree walk, and a resample centered on the observed tally uses that information a second time, shifting the bootstrap distribution off the fitted
proportions; the tilt removes the shift while preserving the observed
dependence among a seed's weight, group and degree. When the tilt is
infeasible, because some fitted group has fewer than five seeds or $\hat y$ lies outside the hull of the tuples, a parametric draw is used instead, each slot's group drawn independently from
$\hat y$, its degree from the group's fitted table and its weight
fixed at the slot's observed value.

\subsection{Calibration Under the HCG Network Model}

\label{sec:hcg-sims}
All simulated samples in this paper are generated by the recruitment process of \citet{fellows2026estimation}. The population is a network with known groups and degrees, either an empirical graph or an HCG graph generated for given groups and degrees, and recruitment takes place over its edges in continuous time.
\begin{enumerate}
  \item The seeds are drawn, and their entry times are set to zero.
  \item Each sampled participant with an unused coupon and at least one unsampled
        neighbor waits an exponentially distributed time, with rate equal to the
        recruitment activity of their group, and then recruits one of their
        unsampled neighbors chosen uniformly at random.
  \item If no sampled participant can recruit, a new seed is drawn.
  \item Recruitment stops at the target sample size, and the entry time of
        each participant is recorded.
\end{enumerate}
Recruitment is along realized edges and without replacement, and the depletion
of the population's edge ends is that modeled by the finite-population branch
of the HCG estimator.

To measure the bootstrap's performance under the HCG population model, populations with three groups in proportion $2{:}3{:}4$ are generated with flow $F = \lambda\, f f^{\top}/f_\cdot + (1-\lambda)\,\mathrm{diag}(f)$, where $f_\cdot = \sum_k f_k$, which runs from within-group ties only at $\lambda = 0$ to proportional mixing at $\lambda = 1$, at $\lambda \in \{0.3, 0.7, 0.85, 1.0\}$, and Poisson
degrees with means of 11 in group 1 and 6 in groups 2 and 3, or 11 in
all three. The sample size is held at $n = 400$ and the population is
shrunk to set the sampling fraction, from $N = 40{,}000$ at $n/N =
0.01$ down to $N = 667$ at $n/N = 0.60$. Six seeds are drawn in
proportion to degree, either from the whole population or, as a worst
case for seed dependence, all from group 1. Each of 500 simulations
per cell is sampled by this process, fit
by both branches of the estimator, and bootstrapped at $B = 500$, with
the replicates always generated from the finite-population form.

Table~\ref{tab:fraction-calibration} reports both branches under both
seed conditions. The finite-population branch is well calibrated across the grid. Its mean absolute bias is at most $0.005$ in every cell, including the
cells seeded entirely from group 1, and
$\mathrm{se}/\mathrm{se}_{true}$ is between $0.89$ and $1.11$. The
small-fraction branch matches it at $n/N = 0.01$, with ratios from
$0.96$ to $1.07$, and degrades as the fraction grows; by $n/N = 0.60$
its ratio ranges from $0.85$ to $1.50$ and its absolute bias reaches
$0.10$. At sampling fractions where the two branches differ, the finite-population branch is the better calibrated.

\begin{table}[p]
\centering
\caption{The parametric bootstrap across the sampling-fraction range on synthetic HCG populations: 32 cells at 500 simulations with $B = 500$ bootstrap replicates, crossing the sampling fraction with the homophily $\lambda$ and the degree spread, equal or differing between groups. Seeds are drawn in proportion to degree, either from the whole population or all from group 1. $\mathrm{se}/\mathrm{se}_{true}$ is the mean bootstrap standard error over the standard deviation of the estimate across simulations, and takes the value 1 under calibration. Bias is the mean absolute bias over the three outcome groups of the cell. The finite-population and small-fraction blocks are the two branches of the estimator applied to the same simulations. The near-census cells at $n/N = 0.90$ are omitted.}
\label{tab:fraction-calibration}
\scriptsize\setlength{\tabcolsep}{3pt}
\begin{tabular}{ll r rrrr rrrr}
\toprule
& & & \multicolumn{4}{c}{finite population} & \multicolumn{4}{c}{small fraction} \\ \cmidrule(lr){4-7}\cmidrule(lr){8-11}
& & & \multicolumn{2}{c}{unbiased seeds} & \multicolumn{2}{c}{biased seeds} & \multicolumn{2}{c}{unbiased seeds} & \multicolumn{2}{c}{biased seeds} \\ \cmidrule(lr){4-5}\cmidrule(lr){6-7} \cmidrule(lr){8-9}\cmidrule(lr){10-11}
$\lambda$ & degrees & $n/N$ & se/se$_{true}$ & $|$bias$|$ & se/se$_{true}$ & $|$bias$|$ & se/se$_{true}$ & $|$bias$|$ & se/se$_{true}$ & $|$bias$|$ \\
\midrule
0.3 & diff & $0.010$ & $1.054$ & $0.001$ & $1.025$ & $0.003$ & $1.063$ & $0.001$ & $1.028$ & $0.004$ \\
 &  & $0.100$ & $1.046$ & $0.002$ & $1.011$ & $0.002$ & $1.079$ & $0.009$ & $1.032$ & $0.021$ \\
 &  & $0.300$ & $0.995$ & $0.001$ & $0.995$ & $0.004$ & $1.054$ & $0.023$ & $1.049$ & $0.056$ \\
 &  & $0.600$ & $0.982$ & $0.001$ & $1.114$ & $0.002$ & $0.847$ & $0.053$ & $0.891$ & $0.101$ \\
0.3 & same & $0.010$ & $1.066$ & $0.001$ & $0.988$ & $0.005$ & $1.069$ & $0.001$ & $0.992$ & $0.007$ \\
 &  & $0.100$ & $1.086$ & $0.004$ & $0.972$ & $0.004$ & $1.119$ & $0.004$ & $0.988$ & $0.018$ \\
 &  & $0.300$ & $1.006$ & $0.001$ & $1.001$ & $0.001$ & $1.069$ & $0.002$ & $1.052$ & $0.042$ \\
 &  & $0.600$ & $0.956$ & $0.000$ & $1.047$ & $0.001$ & $0.865$ & $0.005$ & $0.962$ & $0.075$ \\
0.7 & diff & $0.010$ & $0.959$ & $0.001$ & $0.985$ & $0.001$ & $0.965$ & $0.000$ & $0.990$ & $0.002$ \\
 &  & $0.100$ & $1.001$ & $0.002$ & $1.003$ & $0.001$ & $1.062$ & $0.005$ & $1.062$ & $0.007$ \\
 &  & $0.300$ & $1.006$ & $0.001$ & $0.970$ & $0.001$ & $1.216$ & $0.017$ & $1.182$ & $0.022$ \\
 &  & $0.600$ & $0.922$ & $0.001$ & $0.890$ & $0.002$ & $1.372$ & $0.037$ & $1.330$ & $0.047$ \\
0.7 & same & $0.010$ & $0.996$ & $0.001$ & $1.007$ & $0.001$ & $1.002$ & $0.001$ & $1.010$ & $0.001$ \\
 &  & $0.100$ & $0.967$ & $0.001$ & $1.009$ & $0.001$ & $1.028$ & $0.001$ & $1.071$ & $0.003$ \\
 &  & $0.300$ & $1.020$ & $0.000$ & $0.975$ & $0.002$ & $1.218$ & $0.000$ & $1.185$ & $0.009$ \\
 &  & $0.600$ & $0.999$ & $0.000$ & $0.962$ & $0.001$ & $1.486$ & $0.001$ & $1.476$ & $0.013$ \\
0.85 & diff & $0.010$ & $1.008$ & $0.001$ & $1.042$ & $0.001$ & $1.014$ & $0.001$ & $1.049$ & $0.001$ \\
 &  & $0.100$ & $1.004$ & $0.001$ & $1.023$ & $0.001$ & $1.059$ & $0.004$ & $1.075$ & $0.006$ \\
 &  & $0.300$ & $0.989$ & $0.001$ & $1.019$ & $0.001$ & $1.179$ & $0.016$ & $1.206$ & $0.019$ \\
 &  & $0.600$ & $0.931$ & $0.001$ & $0.942$ & $0.001$ & $1.412$ & $0.034$ & $1.424$ & $0.039$ \\
0.85 & same & $0.010$ & $0.970$ & $0.001$ & $0.997$ & $0.001$ & $0.974$ & $0.001$ & $1.000$ & $0.001$ \\
 &  & $0.100$ & $1.029$ & $0.001$ & $0.999$ & $0.001$ & $1.086$ & $0.000$ & $1.054$ & $0.002$ \\
 &  & $0.300$ & $1.013$ & $0.001$ & $0.942$ & $0.001$ & $1.210$ & $0.001$ & $1.125$ & $0.005$ \\
 &  & $0.600$ & $0.946$ & $0.001$ & $0.965$ & $0.000$ & $1.436$ & $0.000$ & $1.503$ & $0.007$ \\
1.0 & diff & $0.010$ & $0.987$ & $0.002$ & $1.026$ & $0.002$ & $0.991$ & $0.002$ & $1.032$ & $0.002$ \\
 &  & $0.100$ & $1.005$ & $0.000$ & $1.006$ & $0.001$ & $1.052$ & $0.004$ & $1.053$ & $0.006$ \\
 &  & $0.300$ & $0.971$ & $0.001$ & $0.976$ & $0.001$ & $1.135$ & $0.014$ & $1.139$ & $0.016$ \\
 &  & $0.600$ & $0.954$ & $0.001$ & $0.947$ & $0.001$ & $1.397$ & $0.030$ & $1.376$ & $0.034$ \\
1.0 & same & $0.010$ & $1.016$ & $0.002$ & $0.997$ & $0.002$ & $1.021$ & $0.002$ & $1.003$ & $0.002$ \\
 &  & $0.100$ & $0.993$ & $0.002$ & $1.022$ & $0.000$ & $1.042$ & $0.002$ & $1.070$ & $0.001$ \\
 &  & $0.300$ & $0.955$ & $0.001$ & $1.006$ & $0.001$ & $1.123$ & $0.001$ & $1.169$ & $0.003$ \\
 &  & $0.600$ & $0.971$ & $0.001$ & $1.004$ & $0.000$ & $1.418$ & $0.001$ & $1.477$ & $0.005$ \\
\bottomrule
\end{tabular}
\end{table}

The second study evaluates calibration under a declared seed design. The populations are those of the seed simulations of
Section~\ref{sec:seed-hcg}: two groups of 6{,}000 and 4{,}000 in a
population of 10{,}000, focal proportion $0.6$, flow at $\lambda =
0.45$, with light or heavy degrees. Each of 500 simulations draws
$n = 360$ with 20 or 60 seeds under an SRS or PPD declaration, and
both arms are fit to every sample and bootstrapped at $B = 500$. The declared arm is fit with the seed weights and the declaration, and the seeds of its replicates are redrawn by the tilted resample; the convenience arm is fit without the design, and the seeds of its replicates are redrawn as convenience entries.

Table~\ref{tab:seeded-bootstrap} shows both arms with bias at most $0.005$ in absolute value, and both calibrated, with
$\mathrm{se}/\mathrm{se}_{true}$ between $0.93$ and $1.06$ across
degrees, seed counts and declarations. At 20 seeds the tilt is not
always feasible. Under the 60/40 population split, 5.1 percent of
bootstrap calls hold fewer than five seeds in the smaller fitted group, the binomial probability of fewer than five of 20 seeds in a group with fitted share $0.4$, and fall back to the parametric
redraw, a mixture the 20-seed rows inherit. The declared arm also has the smaller mean standard error throughout, which corresponds to the precision gain measured in Section~\ref{sec:seed-hcg}.

\begin{table}[t]
\centering
\caption{The seeded bootstrap under both seed treatments: 500 simulations per cell at $n = 360$ with $B = 500$ bootstrap replicates, on a two-group population with truth $0.6$. The declared arm fits the seed design and bootstraps it with the calibrated tilt; the convenience arm ignores the design and redraws its seeds as convenience entries. SD is the standard deviation of the estimate across simulations and mean SE is the average bootstrap standard error; their ratio $\mathrm{se}/\mathrm{se}_{true}$ takes the value 1 under calibration.}
\label{tab:seeded-bootstrap}
\footnotesize\setlength{\tabcolsep}{4pt}
\begin{tabular}{lrl rrrr rrrr}
\toprule
& & & \multicolumn{4}{c}{design declared} & \multicolumn{4}{c}{convenience} \\ \cmidrule(lr){4-7}\cmidrule(lr){8-11}
degrees & seeds & design & bias & SD & mean SE & $\mathrm{se}/\mathrm{se}_{true}$ & bias & SD & mean SE & $\mathrm{se}/\mathrm{se}_{true}$ \\
\midrule
heavy & 20 & PPD & $0.003$ & $0.050$ & $0.049$ & $0.978$ & $0.001$ & $0.053$ & $0.054$ & $1.004$ \\
 & 20 & SRS & $0.004$ & $0.049$ & $0.047$ & $0.971$ & $0.001$ & $0.054$ & $0.053$ & $0.982$ \\
 & 60 & PPD & $-0.001$ & $0.049$ & $0.046$ & $0.943$ & $-0.004$ & $0.059$ & $0.057$ & $0.963$ \\
 & 60 & SRS & $0.001$ & $0.042$ & $0.042$ & $0.982$ & $0.002$ & $0.060$ & $0.056$ & $0.927$ \\
light & 20 & PPD & $-0.001$ & $0.045$ & $0.046$ & $1.029$ & $-0.002$ & $0.048$ & $0.051$ & $1.049$ \\
 & 20 & SRS & $-0.001$ & $0.044$ & $0.045$ & $1.039$ & $0.000$ & $0.048$ & $0.051$ & $1.061$ \\
 & 60 & PPD & $0.001$ & $0.041$ & $0.042$ & $1.026$ & $-0.001$ & $0.054$ & $0.054$ & $1.008$ \\
 & 60 & SRS & $0.000$ & $0.042$ & $0.040$ & $0.953$ & $0.005$ & $0.054$ & $0.053$ & $0.988$ \\
\bottomrule
\end{tabular}
\end{table}

\section{The Latent Bottleneck Bootstrap}
\label{sec:lbb}

The previous section established that under the HCG model, which includes group degree structure and homophily, the parametric bootstrap
is well calibrated. However, real networks have more complex and
varied underlying network structures that are not represented in the HCG model. One example of this is an unobserved bottleneck.

\begin{figure}[ht]
\centering
\includegraphics{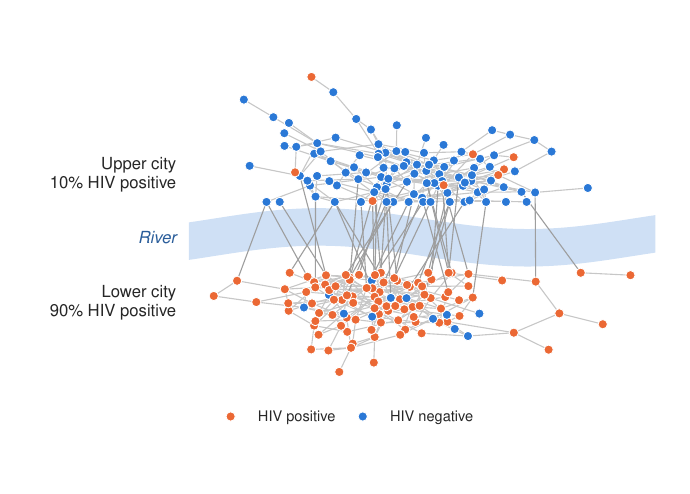}
\caption{An illustrative instance of the river example with 216
individuals, built by the same construction as the population of
Table~\ref{tab:hidden-block}. Points are individuals, colored by HIV
status, and lines are network ties. The construction places half of the
population on each side of the river, makes 90\% of individuals below the
river and 10\% above it HIV positive, and has about 10\% of ties cross the
river, with ties placed without regard to HIV status given the side.}
\label{fig:river}
\end{figure}

Consider a scenario where a river divides a city of $N = 8{,}000$, with
half the population on each side (Figure~\ref{fig:river}). Below the river,
90\% of the population is HIV infected. Above the river only 10\% are,
resulting in a true prevalence of $P(\mathrm{HIV}) = 0.5$. This would not matter to
our estimators, except that only 10\% of edges cross between the lower city
and the upper city (i.e. there is high homophily on the lower/upper axis).
With no other structural effects, this is a four-group HCG model (HIV+ \& upper, HIV+ \& lower, HIV- \& upper, HIV- \& lower),
the cross of the outcome with the context, which we will call the four
colors.

To an analyst who sees only HIV status, nothing in the data indicates the hidden structure. The induced homophily on the outcome is moderate, a Coleman homophily of $0.52$, in line with the mixture arithmetic, and far
below the $0.8$ on the hidden axis that produces it.

\begin{table}[t]
\centering
\caption{One synthetic four-color HCG population ($N = 8,000$, the cross of a binary outcome with a binary context, $P(A \mid \mathrm{low}) = 0.90$ and 10\% cross-context edge ends), with 500 paired replicates at $n = 450$ and $B = 100$ bootstrap replicates. Both arms are fit on the same crawl and estimate the same quantity, $P(A) = 0.499$, and differ in whether the context variable is observed: the hidden arm collapses the four colors to the outcome margin before fitting. $\mathrm{se}/\mathrm{se}_{true}$ is the mean bootstrap SE over the true sampling SE and takes the value 1 under calibration, with a Monte Carlo band of $\pm0.033$.}
\label{tab:hidden-block}
\small
\begin{tabular}{l rrrr}
\toprule
 & bias & true SE & mean bootstrap SE & $\mathrm{se}/\mathrm{se}_{true}$ \\
\midrule
context hidden & $-0.004$ & $0.080$ & $0.045$ & $0.557$ \\
context known & $0.001$ & $0.064$ & $0.065$ & $1.009$ \\
\bottomrule
\end{tabular}
\end{table}

Table~\ref{tab:hidden-block} shows the effect of running HCG estimates and bootstrap variance
estimates on this example. In the context-known condition, the HCG is built on
the four color categories. When context is hidden, the HCG is only run on HIV status
and the underlying bottleneck is considered unobserved.

In 500 simulations, the HCG estimator is unbiased whether or not the context is
known; however, the true standard error of the estimate is higher (0.080) when
the context is hidden as compared to when it is known (0.064). The bootstrap
standard error is well calibrated when the context is known, whereas the standard
error is roughly half as large as it should be in the case where the context is hidden.
This indicates that hidden network structures can have a large effect on the resulting
bootstrap variance estimates even while the point estimates remain unbiased.

The latent bottleneck bootstrap generalizes the example. In practice
the context is not observed, and no list of candidate covariates can
be trusted to contain it. The sample does contain information about the bottleneck, as correlation along the recruitment tree. In the river example,
two participants separated by two or three recruitment steps are usually on
the same side of the river, so their HIV statuses agree more often than
a chain fitted to HIV status alone predicts. The fitted chain agrees with
the observed correlation between a recruiter and a recruit, since
$\hat\theta$ is estimated from exactly those pairs, and the excess
appears only at longer distances in the tree.

Under the fitted chain, the correlation between participants separated by $\tau$
recruitment steps is determined by $\hat\theta$; a hidden homophilous
context adds correlation beyond it. The method models the context as a
latent group attached to each participant, fits the strength of the latent
layer to the excess correlation observed at tree distances two and
three, and bootstraps from the fitted color model. For a sample with no excess correlation the method is the bootstrap of Section~\ref{sec:bootstrap} unchanged.

The latent bottleneck construction has a very specific generating model.
There is, frankly, no reason to believe that this generating model is
a good approximation of the truth in real networks. However, the underlying
model, with its close connection to ARMA(1,1), is a means to an end:
a way to model the excess long-distance correlations between individuals
induced by unobserved network structures. If the latent bottleneck model
can approximate the first-, second- and third-order dependencies along the
recruitment tree, then there is good reason to believe that it will
well approximate the true recruitment-induced variability.

Each person in the replicate population has, besides their group $k \in
\{1, \dots, m\}$, a latent group $z \in \{1, \dots, m\}$ indexed by the
same levels, and the pair $(k, z)$ is the person's color, the
construction of the river example with the latent groups playing the role of
the river. Two parameters govern the layer: an amplitude vector
$a = (a_1, \dots, a_m)$ with $a_z \in [0, 0.99]$, where $\sqrt{a_z}$ is the probability that a person with latent group $z$ is assigned group $z$ directly, and a persistence rate
$r \in (0, 0.95]$ shared by all latent groups; at $r = 0$ the latent group is drawn afresh at every recruitment and the layer is inert, the group sequence being the fitted chain itself. For a two-group outcome the
autocorrelation structure induced by the latent layer is close to that of an
ARMA(1,1) process. Let $\hat\mu$ be the stationary law of $\hat\theta$, the fitted share of edge ends in each group, $\hat\mu_k = \hat f_k / \sum_j \hat f_j$ (Section~\ref{sec:hcg}). Along each recruitment edge the latent group is updated by the chain
$$
H(z, z') = r\, \delta_{z z'} + (1 - r)\, \hat\mu_{z'} ,
$$
with $\delta$ the Kronecker delta, and the recruit therefore keeps their recruiter's latent group with probability $r$ and draws a fresh latent group from
$\hat\mu$ otherwise. For a person with latent group $z$, group probabilities are reweighted by the likelihood ratio matrix
$$
\Gamma[z, k] = \sqrt{a_z}\, \frac{\delta_{k z}}{\hat\mu_k}
             + (1 - \sqrt{a_z}) ,
$$
the matrix form of the statement that a person with latent group $z$ is assigned group $z$ with probability $\sqrt{a_z}$ and otherwise has their group drawn afresh from $\hat\mu$. In the color chain, a recruitment step from $(k, z)$ to $(l, z')$ has probability
$$
Q\big[(k,z) \to (l,z')\big]
 = H(z, z')\,
   \frac{\theta^\star_{k,l}\, \Gamma[z', l]}
        {\sum_j \theta^\star_{k,j}\, \Gamma[z', j]} ,
$$
read generatively as the latent group being drawn first and the observed group then being drawn from the base row $\theta^\star_{k \cdot}$ reweighted by $\Gamma$ at the recruit's latent group.

The base kernel $\theta^\star$ is not $\hat\theta$. It is chosen so
that the color chain, collapsed back to groups, reproduces the
fitted mixing exactly. With $\mu_Q$ the stationary law of $Q$ and
$\mu_Q(k) = \sum_z \mu_Q(k, z)$ its group marginal, the collapsed one-step
mixing is
$$
C(\theta^\star)_{k,l}
 = \sum_z \frac{\mu_Q(k, z)}{\mu_Q(k)}
   \sum_{z'} Q\big[(k,z) \to (l,z')\big] ,
$$
and $\theta^\star$ solves $C(\theta^\star) = \hat\theta$.

The equation is solved by a multiplicative iteration. Each row of $C$ is a
mixture, over the latent group of the recruit, of reweighted copies of the
corresponding row of $\theta^\star$,
$$
C(\theta^\star)_{k,\cdot} = \sum_{z'} \alpha_{k z'}\, q^{(z')}_{k,\cdot} ,
\qquad
q^{(z')}_{k,l} = \frac{\theta^\star_{k,l}\, \Gamma[z', l]}
                      {\sum_j \theta^\star_{k,j}\, \Gamma[z', j]} ,
\qquad
\alpha_{k z'} = \sum_z \frac{\mu_Q(k, z)}{\mu_Q(k)}\, H(z, z') .
$$
For a row $k$ with its weights $\alpha_{k,\cdot}$ held fixed, the matrix with
entries $\alpha_{k z'}\, q^{(z')}_{k,l}$ is the joint law of the latent group
and the group of a recruit of a group $k$ recruiter. It is the positive matrix
$\Gamma$ with its rows scaled by $\alpha_{k z'} / \sum_j \theta^\star_{k,j}
\Gamma[z', j]$ and its columns scaled by $\theta^\star_{k,l}$. Its row sums are
$\alpha_{k,\cdot}$ by construction, and the equation $C(\theta^\star)_{k,\cdot}
= \hat\theta_{k,\cdot}$ states that its column sums are $\hat\theta_{k,\cdot}$.
The row of the base kernel is therefore the column scaling that brings $\Gamma$
to prescribed row and column sums, and the iteration
$$
\theta^{\star} \;\leftarrow\; \mathrm{rownorm}\big(
  \theta^{\star} \odot \hat\theta \oslash C(\theta^{\star}) \big) ,
$$
with the product ($\odot$) and quotient ($\oslash$) taken elementwise, is, row
by row, one pass of the algorithm of \citet{sinkhorn1967} for that scaling. The
current row scaling is read from $\theta^\star_{k,\cdot}$, and the column
scaling is then reset so that the column sums equal $\hat\theta_{k,\cdot}$. At
$a \equiv 0$ all entries of $\Gamma$ equal one and a single pass gives
$\theta^\star = \hat\theta$. A fixed point of the iteration satisfies
$C(\theta^\star) = \hat\theta$ on the support of $\theta^\star$. The iteration
is started at $\hat\theta$ and stopped when $\max |C(\theta^\star) -
\hat\theta| < 10^{-8}$, and the weights $\alpha$, which depend on
$\theta^\star$ through the stationary law $\mu_Q$, are recomputed at each
pass.

With the weights ($\alpha$) held fixed the iteration is Sinkhorn's algorithm exactly. It
therefore converges from any starting point to the unique solution
\citep{sinkhorn1967, franklinlorenz1989}. With the weights
recomputed, two results hold at every amplitude and rate below one
(Appendix~\ref{app:sinkhorn}). For a two-group
outcome the iteration converges from any starting point to the unique
solution (Theorem~\ref{thm:binary}). For any number of groups the collapsed
mixing $C(\theta^\star)$, averaged over the passes of the iteration, converges
to $\hat\theta$ at a rate inversely proportional to the number of passes
(Theorem~\ref{thm:averaged}), so that an iteration that did not converge would
have to oscillate around the target. We have no proof that the iteration itself
converges for three or more groups.
If an iteration step does not bring the fixed point closer to
satisfaction, halving the step size may be used as a line search approach but this does not seem to be necessary in practice. The
hundreds of thousands of $\theta$ fits in the simulations of Section~\ref{sec:sims} all take the full step, and not one of them failed to converge.

For a candidate $(a, r)$ the model's correlation at tree distance
$\tau$ is computed from the solved kernel, per group,
$$
\rho^{\mathrm{mod}}_\tau(k)
 = \frac{P^{(\tau)}_{k} - \mu_Q(k)^2}{\mu_Q(k)\,\big(1 - \mu_Q(k)\big)},
\qquad
P^{(\tau)}_{k} = \sum_{z, z'} \mu_Q(k, z)\,
  Q^\tau\big[(k,z) \to (k,z')\big] ,
$$
and the reference is the same quantity under the fitted chain without the latent layer,
$$
\rho^{\hat\theta}_\tau(k)
 = \frac{\hat\mu_k\, (\hat\theta^{\,\tau})_{k k} - \hat\mu_k^2}
        {\hat\mu_k\,\big(1 - \hat\mu_k\big)} .
$$

The sample quantities are defined on the recruitment forest. A pair of
sampled participants at tree distance two is a grandparent pair or a
sibling pair; at distance three, a great-grandparent pair or an
avuncular pair, the pairing of a participant with a sibling of their
recruiter. For an indicator vector $y$ and a pair set $\mathcal{P}$
the symmetrized pair correlation is
$$
\hat\rho(y; \mathcal{P})
 = \frac{ |\mathcal{P}|^{-1} \sum_{(i,i') \in \mathcal{P}} y_i\, y_{i'}
        - \bar y_{\mathcal{P}}^2 }
        { \bar y_{\mathcal{P}}\, (1 - \bar y_{\mathcal{P}}) },
$$
with $\bar y_{\mathcal{P}}$ the mean of $y$ over pair endpoints
counted once per appearance, and a pair set entering only when it contains at least ten pairs. We write $\hat\rho_\tau(k)$ for the count-weighted
average of $\hat\rho$ over the lag $\tau$ pair sets applied
to the indicator of group $k$. The targets of the fit are the excess
correlations
$$
\hat e_{\tau,k} = \hat\rho_\tau(k) - \rho^{\hat\theta}_\tau(k),
\qquad \tau = 2, 3 ,
$$
and the live set $\mathcal{L} = \{k : \hat e_{2,k} \text{ finite and }
> 0\}$. A group outside the live set has $a_k = 0$ throughout, a
normal outcome rather than a failure.

At a fixed rate $r$, the amplitudes are chosen so that the model minimizes the squared
difference between the model's lag-two excess and the observed excess
$$
 \hat a(r) = \textrm{argmin}_{a \in [0,\, 0.99]^{\mathcal{L}}}                                                
\sum_{k \in \mathcal{L}}                                                                                     
\big( e^{\mathrm{mod}}_{2,k}(a, r) - \hat e_{2,k} \big)^2 ,   
$$
where $e^{\mathrm{mod}}_{2,k} =
\rho^{\mathrm{mod}}_2(k) - \rho^{\hat\theta}_2(k)$ is the model excess.

As $a$ is of relatively low dimension, optimization can be performed numerically with relative ease.
The approach we take for each step of the optimization is to first mirror the derivation of the update for $\theta^\star$ and perform
a line search along that direction. If the update is not a descent direction, then each element
of $a$ is optimized in a sequential sweep using Brent.

The initial proposed update uses the same intuition as the update for $\theta^\star$. A
person's group depends on their latent group through $\Gamma$ with weight
$\sqrt{a}$, and under $H$ the latent group is retained over two recruitment
steps with probability $r^2$. Newton's method for $\log
e^{\mathrm{mod}}_{2,k} = \log \hat e_{2,k}$ in the logarithms of the
amplitudes, with the Jacobian $\partial \log e^{\mathrm{mod}} / \partial \log
a$ replaced by the identity, its value when the excess of each group is
proportional to its own amplitude alone, gives
$$
\log a \;\leftarrow\; \log a_k + \log \hat e_{2,k} - \log e^{\mathrm{mod}}_{2,k} ,
$$
that is,
$$
a_k \leftarrow a_k\, \hat e_{2,k} / e^{\mathrm{mod}}_{2,k}.
$$

With methods for fitting $\theta*$ given $a$ and $r$ and methods for fitting $a$ given $r$,
all that remains is to fit $r$. This is done by profiling $r$.
\begin{enumerate}
\item Compute the chain references $\rho^{\hat\theta}_\tau(k)$ for
  $\tau = 2, 3$, the excesses $\hat e_{\tau,k}$, and the live set. If
  the live set is empty the fit is $a \equiv 0$, the rate is
  unidentified and not reported, and the bootstrap is the parametric bootstrap of Section~\ref{sec:bootstrap}.
\item For each candidate rate $r$, solve for $\hat a(r)$.
\item Score the candidate by the pair-count-weighted misfit at lags two
  and three,
  $$
  \mathrm{SSE}(r) = \sum_{\tau = 2, 3} w_\tau \sum_{k \in \mathcal{L}}
  \big( \hat e_{\tau,k} - e^{\mathrm{mod}}_{\tau,k}(\hat a(r), r) \big)^2 ,
  $$
  with $w_\tau$ proportional to the number of lag $\tau$ pairs in the
  forest. A pair correlation near zero has variance of order one over the
  pair count, so these are inverse-variance weights up to a common factor.
  The lag-two term vanishes whenever the amplitudes reproduce the lag-two
excesses and matters only when they cannot, where it steers the rate away
  from values at which the targets are out of reach. The criterion is a
  minimum-distance criterion rather than a likelihood; no inference is drawn
  from its curvature.
\item Evaluate the criterion on the grid $r \in \{0.15, 0.25, \dots,
  0.95\}$, refine in steps of $0.02$ within $0.08$ of the grid minimizer
  and inside the range of the grid, and take the overall argmin, flagged
  when it lands at the upper edge.
\end{enumerate}

The amplitudes are not point identified, and the method does not depend on their identification. Distinct amplitude vectors give the same lag-two excesses, and the replicate model depends only on matching the excess correlations. The fitted $a$ is a nuisance parameter of the replicate model, reported as a diagnostic and never as an estimate, and it
enters the bootstrap as fitted, with no shrinkage, penalty or
reweighting anywhere.

The bootstrap is the HCG bootstrap of Section~\ref{sec:bootstrap} applied to the color components. The fitted color model is computed once, the kernel $Q$ at $(a, \hat r)$ together with the
latent group posterior
$$
h(z \mid k) = \frac{\hat\mu_z\, \Gamma[z, k]}
                   {\sum_{z'} \hat\mu_{z'}\, \Gamma[z', k]} .
$$
The generator of Section~\ref{sec:bootstrap} is then run with the colors in the role of the groups. It takes a fitted model as a transition matrix, a vector of group shares and a sample with a group and a degree on every participant, and it is handed the color model in exactly that form.
\begin{itemize}
\item \emph{Groups.} The $m^2$ colors $(k, z)$, each participant's outcome group crossed with their latent group. In each replicate the observed sample is colored afresh, every participant's latent group drawn from $h(\cdot \mid k_i)$ given their observed group. The coloring is redrawn rather than held fixed because a single coloring is one realization of the latent field, and conditioning on it would leave out the very variation the layer is there to add.
\item \emph{Transition probabilities.} The $m^2 \times m^2$ kernel $Q$ at $(a, \hat r)$ replaces $\hat\theta$. Its collapse to groups is $\hat\theta$ by construction, so the one-step mixing of the replicate world is the fitted mixing and the layer alters the dependence at two or more steps only.
\item \emph{Shares.} The color shares are $\hat y_k\, h(z \mid k)$, and the population counts are these shares scaled to $N$ and rounded, the largest color absorbing the rounding remainder.
\item \emph{Degrees.} The per-color degree tables are built as the per-group tables of Section~\ref{sec:bootstrap} are, from the estimate's weights for the participants colored $(k, z)$, aggregated over their observed degrees and scaled to the color's population count. A color therefore inherits the degree distribution of the members of group $k$ who were colored into it, and because the coloring is new in every replicate, so are the tables. Draws deplete the tables as before.
\item \emph{Seeds.} The seed slots are colored with everyone else. When the seeds were a convenience sample, the slots are then resampled with replacement from the observed seed tuples, now a color and a degree. Under a declared seed design the redraw of Section~\ref{sec:bootstrap} applies to the colors; the calibrated tilt requires five seeds in every color, which $m^2$ colors and a handful of seeds do not provide, so in practice each slot's color is drawn from the color shares and its degree from that color's table.
\end{itemize}
The tree is walked as in Section~\ref{sec:bootstrap}, a recruit's color drawn from the row of $Q$ for their recruiter's color with the same depletion adjustment and their degree a size-biased draw from their color's table. The latent groups are then removed from the replicate, the $m$-group estimator is refit with the options of the original fit, and the standard error is the standard deviation of the refit estimates over the $B$ replicates. The identification checks of Section~\ref{sec:bootstrap} are applied to the observed fit before the color model is constructed; they are not applied to the color model itself, whose cross-color mass is positive by construction.

\section{Simulations In Empirical Networks} \label{sec:sims}

The empirical panel consists of nine networks. Two of the networks, Project 90 and Pokec, have several outcomes, and each combination of a network and an outcome is simulated separately, 23 combinations in all. People with a missing value of the outcome are removed before the largest connected component is taken, and the population size of a cell therefore depends on its outcome. Outcomes with many levels are coarsened to their largest groups and a pooled remainder, and the proportions and Coleman homophily below refer to the coarsened outcome. At the panel's sample size of $n = 300$ the sampling fraction ranges from $0.02$ to $0.30$.
\begin{description}
  \item[cora] Computer science papers linked by citation \citep{mccallum2000},
    with $N = 2{,}485$ and a mean degree of $4.1$. The outcome is the paper's
    topic, coarsened to genetic algorithms ($0.16$), neural networks ($0.29$),
    probabilistic methods ($0.15$) and the remaining topics ($0.39$). The Coleman homophily is $0.80$, and few edges join papers on different topics.
  \item[email] The email network of a European research institution
    \citep{yin2017, snap}, with $N = 986$ and a mean degree of $32.6$. The
    outcome is the department, coarsened to the three largest departments
    ($0.06$, $0.09$ and $0.11$) and the remaining departments ($0.74$), at
    Coleman homophily $0.47$. It is the smallest network in the panel, and a
    sample of 300 is $30$ percent of the population.
  \item[hamster] The friendship network of the hamsterster pet website
    \citep{kunegis2013}, with $N = 1{,}996$ and a mean degree of $16.1$. The
    outcome is the species of pet, Syrian ($0.32$), dwarf ($0.22$) or other
    ($0.46$), at Coleman homophily $0.19$. A second cell restricts the network to accounts in the United States, with $N = 1{,}286$, a mean degree of $13.5$ and Coleman homophily $0.18$.
  \item[lastfm] A friendship network of users of the LastFM music service in
    Asian countries \citep{rozemberczki2020, snap}, with $N = 7{,}624$ and a
    mean degree of $7.3$. The outcome is the user's country, coarsened to the
    three largest countries ($0.14$, $0.17$ and $0.21$) and the remaining
    countries ($0.48$). Its Coleman homophily of $0.88$ is the highest in the
    panel.
  \item[polblogs] Hyperlinks among political blogs written during the 2004 presidential election in the United States \citep{adamicglance2005, netzschleuder}, with $N = 1{,}222$ and a
    mean degree of $27.4$. The outcome is political leaning, left ($0.48$) or
    right ($0.52$), at Coleman homophily $0.81$.
  \item[twitch\_DE, twitch\_PTBR] Friendships among German-
and Portuguese-language streamers on Twitch \citep{rozemberczki2021, snap}, with
    $N = 9{,}498$ and $1{,}912$. The outcome is partner status, held by $0.06$
    and $0.15$ of streamers. Partners have mean degrees of $183$ and $105$,
    against $22$ and $20$ for other streamers, and tie preferentially to
    non-partners, at Coleman homophily $-0.25$ and $-0.27$. They are the
    panel's only networks with negative homophily, and the outcome is rare and
    concentrated in the highest-degree members.
  \item[Project 90] The network of social, sexual and drug ties in a high-risk
heterosexual population in Colorado Springs \citep{klovdahl1994},
    in the distribution of \citet{goelsalganik2010}. Nodes of degree one whose neighbor has a higher degree are removed, since many of them are people named by a respondent but never surveyed, and the largest connected component has $N$ between $3{,}421$ and $3{,}619$,
    depending on the outcome, and a mean degree of $9.7$. The eight outcomes
    are binary indicators of race (nonwhite, $0.26$), gender (female,
    $0.44$), sex work ($0.06$), purchase of sex work ($0.07$), drug dealing
    ($0.08$), being a housewife ($0.07$), disability ($0.05$) and
    unemployment ($0.20$), with Coleman homophily from $0.02$ for gender to
    $0.57$ for race. Several outcomes are tied to degree, with mean degrees of
    $24.6$ for sex workers, $19.8$ for drug dealers and $16.7$ for the
    unemployed.
  \item[Pokec] A Slovak online friendship network \citep{takac2012, snap},
    restricted to the reciprocated ties among users in one region, with $N$
    between $3{,}328$ and $14{,}543$ and mean degree between $5.3$ and
    $13.6$, depending on the outcome. The seven outcomes are gender
    (Coleman homophily $0.07$), attitude to casual sex in three levels
    ($0.04$), smoking ($0.16$), alcohol use ($0.22$), education in four
    levels ($0.33$) and as basic against any further education ($0.43$),
    and age in four bands ($0.45$).
\end{description}
The networks in this panel were chosen for their diversity, applicability and, in some cases,
extreme structure. Project 90 was chosen based on the fact that it is one of the only 
networks available for an at-risk population and is therefore potentially close to something that
could be seen in the field. Pokec and hamster are real social networks and
are the next most applicable networks to RDS sampling. 

The remaining networks are adversarial, in that they exhibit extreme network structures
that one might expect would cause difficulty for estimation. cora, lastfm and polblogs all
have extremely high homophily. Both twitch\_DE and twitch\_PTBR have negative homophily.
email is the smallest network and thus the most likely to show large sample fraction effects.

The 23 combinations give 44 cells, one for each level of each outcome, after the second level of each binary outcome is omitted. Samples are drawn by the process of Section~\ref{sec:hcg-sims}, with eight seeds, three coupons per participant and equal recruitment activity across groups, and the seeds are drawn with probability proportional to degree and treated by the estimators as a convenience sample.

Each of 2{,}000 simulations per cell draws a sample of $n = 300$ and attaches a standard error by each of seven methods, each at $B = 100$. Five of them are applied to the reversible HCG estimate: the classical design-based variance with the fitted weights, the Salganik bootstrap, the tree bootstrap, the parametric HCG bootstrap of Section~\ref{sec:bootstrap}, and the latent bottleneck bootstrap. For these five the point estimator is the same in every column, so that
no resampling scheme is judged on the reliability of the estimator it is usually paired with; the Salganik and tree bootstraps run their own
resampling with the HCG estimator recomputed on every resample.
The SS bootstrap of \citet{gile2011} and the neighborhood bootstrap of \citet{yauck2022} cannot be paired with any estimator but the one they are hard coded with. The implementation of the SS bootstrap estimates its replicates internally with SS weights, and the replicates of the neighborhood bootstrap are pooled neighborhoods in the recruitment tree with no recruitment structure of their own, on which the HCG estimator cannot be computed. Each is therefore applied to the estimator it is implemented with, the SS estimator and the RDS-II estimator of \citet{volzheckathorn2008} respectively, on the same samples. Calibration is scored as the mean bootstrap SD across simulations over the true sampling SD of the estimate the method is applied to. The identification checks of Section~\ref{sec:bootstrap} apply to the HCG and latent bottleneck columns, which return no standard error on the same samples, most of them on the lastfm network, where roughly a third of samples contain a group that
recruited only within itself; the other five methods have no such check and return a standard error on every sample.

\begin{figure}[t]
\centering
\includegraphics[width=\textwidth]{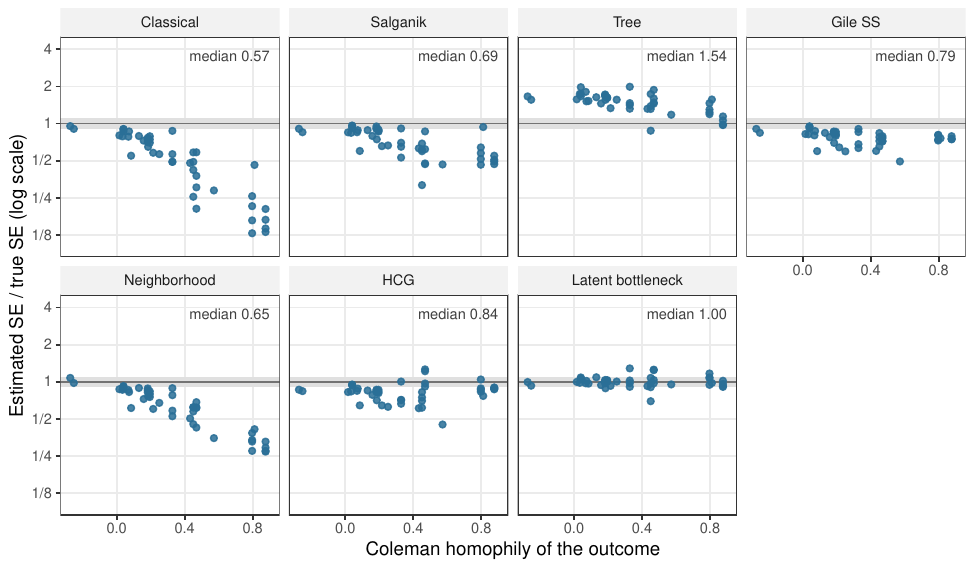}
\caption{Estimated standard error over the true standard error for the seven
variance methods in the 44 cells of Table~\ref{tab:comparator-empirical},
against the Coleman homophily of the outcome, on a log scale. The horizontal line marks
calibration and the shaded band $\pm 10$ percent of it. The label in each
panel is the median over the cells. The Gile SS and neighborhood bootstraps
are scored against the true SD of the SS and RDS-II estimators, and the
other five methods against that of the reversible HCG estimator.}
\label{fig:calibration-coleman}
\end{figure}

\begin{table}[t]
\centering
\caption{Summary of Table~\ref{tab:comparator-empirical} over its 44 cells. Entries are the mean bootstrap SD over 2000 simulations divided by the true sampling SD, which takes the value $1.00$ under calibration. The Gile SS and neighborhood bootstraps are scored against the true SD of the SS and RDS-II estimators, and the other five methods against that of the reversible HCG estimator. The middle columns count the cells whose ratio falls within $10\%$ and $20\%$ of $1$, and the last two give the smallest and largest ratio attained.}
\label{tab:comparator-summary}
\small
\begin{tabular}{l r rr rr}
\toprule
& & \multicolumn{2}{c}{cells near 1} & \multicolumn{2}{c}{extremes} \\ \cmidrule(lr){3-4}\cmidrule(lr){5-6}
method & median & within $10\%$ & within $20\%$ & lowest & highest \\
\midrule
classical & $0.57$ & $4/44$ & $8/44$ & $0.13$ & $0.95$ \\
Salganik & $0.69$ & $9/44$ & $19/44$ & $0.32$ & $0.96$ \\
tree bootstrap & $1.54$ & $3/44$ & $7/44$ & $0.88$ & $1.99$ \\
Gile SS bootstrap & $0.79$ & $5/44$ & $20/44$ & $0.49$ & $0.95$ \\
neighborhood bootstrap & $0.65$ & $4/44$ & $15/44$ & $0.27$ & $1.07$ \\
HCG & $0.84$ & $7/44$ & $28/44$ & $0.45$ & $1.26$ \\
latent bottleneck & $1.00$ & $38/44$ & $40/44$ & $0.70$ & $1.28$ \\
\bottomrule
\end{tabular}
\end{table}

Table~\ref{tab:comparator-summary} summarizes the 44 cells and
Table~\ref{tab:comparator-empirical} reports each one. The classical variance and the Salganik bootstrap understate the uncertainty, at medians of $0.57$ and $0.69$. The classical variance falls to an eighth of the truth in the worst cells, and the lowest ratio of the Salganik bootstrap is $0.32$. The tree bootstrap overstates it, a median of $1.54$, and falls
below $1$ in three cells. The SS bootstrap understates the uncertainty of the SS estimator in every cell, with a median of $0.79$ and a largest ratio of $0.95$, and the neighborhood bootstrap understates that of the RDS-II estimator in 43 of the 44 cells, with a median of $0.65$. The parametric HCG bootstrap, calibrated on its own model in Section~\ref{sec:bootstrap}, has a median of $0.84$ on the real networks, consistent with the aggregation mechanism of the river example. The latent bottleneck bootstrap has a median of $1.00$, with 38
of the 44 cells within 10 percent of calibration and 40 within 20,
extremes of $0.70$ and $1.28$, and no systematic direction. The contrast is larger at higher homophily. In the ten cells with Coleman
homophily above $0.5$, the classical variance is on average a fifth of the true SD, the neighborhood bootstrap $0.32$, the Salganik bootstrap $0.56$, the SS bootstrap $0.74$, the HCG bootstrap $0.84$, and the latent bottleneck $1.00$. Figure~\ref{fig:calibration-coleman} shows the ratio of each method in each cell against the Coleman homophily of the network.

\begin{table}[p]
\centering
\caption{Seven variance estimators on the empirical panel. Each entry is the mean bootstrap SD over 2000 simulations divided by the true sampling SD of the estimate the method is applied to, which takes the value $1.00$ under calibration, falls below $1$ when uncertainty is understated and rises above $1$ when it is overstated. The classical, Salganik, tree, HCG and latent bottleneck (LB) columns are applied to the reversible HCG estimator. The Gile SS bootstrap is applied to the SS estimator and the neighborhood bootstrap (neighb.) to the RDS-II estimator, each scored against the true SD of its own estimator on the same samples. All columns use $n = 300$ and $B = 100$. The Coleman homophily of each network is given in parentheses and prop. is the population proportion of the level. Complementary levels of a binary outcome are omitted because they repeat their partner exactly.}
\label{tab:comparator-empirical}
\footnotesize
\begin{tabular}{ll r rrrrrrr}
\toprule
network (Coleman) & level & prop. & classical & Salganik & tree & Gile & neighb. & HCG & LB \\
\midrule
cora (0.80) & Genetic alg. & $0.16$ & $0.13$ & $0.52$ & $1.19$ & $0.81$ & $0.28$ & $1.04$ & $1.08$ \\
 & Neural nets & $0.29$ & $0.26$ & $0.64$ & $1.46$ & $0.81$ & $0.38$ & $0.88$ & $1.17$ \\
 & Other & $0.39$ & $0.21$ & $0.58$ & $1.30$ & $0.74$ & $0.34$ & $0.86$ & $1.07$ \\
 & Prob. methods & $0.15$ & $0.16$ & $0.46$ & $1.23$ & $0.73$ & $0.33$ & $0.83$ & $0.94$ \\
email (0.47) & d1 & $0.06$ & $0.30$ & $0.48$ & $1.48$ & $0.72$ & $0.61$ & $0.97$ & $1.03$ \\
 & d14 & $0.09$ & $0.20$ & $0.47$ & $1.45$ & $0.72$ & $0.42$ & $1.26$ & $1.24$ \\
 & d4 & $0.11$ & $0.58$ & $0.86$ & $1.88$ & $0.76$ & $0.68$ & $0.91$ & $0.97$ \\
 & other & $0.74$ & $0.38$ & $0.62$ & $1.60$ & $0.79$ & $0.62$ & $1.22$ & $1.25$ \\
hamster (0.20) & Dwarf & $0.22$ & $0.70$ & $0.86$ & $1.63$ & $0.80$ & $0.75$ & $0.81$ & $1.00$ \\
 & Other & $0.46$ & $0.79$ & $0.89$ & $1.62$ & $0.86$ & $0.84$ & $0.86$ & $1.03$ \\
 & Syrian & $0.32$ & $0.74$ & $0.88$ & $1.61$ & $0.82$ & $0.79$ & $0.83$ & $1.02$ \\
hamster\_us (0.18) & Dwarf & $0.19$ & $0.71$ & $0.90$ & $1.71$ & $0.83$ & $0.82$ & $0.82$ & $0.97$ \\
 & Other & $0.49$ & $0.75$ & $0.92$ & $1.67$ & $0.85$ & $0.86$ & $0.85$ & $1.02$ \\
 & Syrian & $0.32$ & $0.77$ & $0.95$ & $1.72$ & $0.86$ & $0.88$ & $0.86$ & $1.03$ \\
lastfm (0.88) & c0 & $0.14$ & $0.13$ & $0.47$ & $0.97$ & $0.75$ & $0.27$ & $0.88$ & $0.92$ \\
 & c10 & $0.17$ & $0.14$ & $0.49$ & $0.98$ & $0.75$ & $0.28$ & $0.87$ & $0.91$ \\
 & c17 & $0.21$ & $0.17$ & $0.51$ & $1.06$ & $0.75$ & $0.29$ & $0.89$ & $0.96$ \\
 & other & $0.48$ & $0.20$ & $0.55$ & $1.14$ & $0.79$ & $0.33$ & $0.90$ & $1.02$ \\
p90\_disabled (0.07) & no & $0.95$ & $0.78$ & $0.85$ & $1.81$ & $0.80$ & $0.86$ & $0.84$ & $0.97$ \\
p90\_drug.dealer (0.18) & no & $0.92$ & $0.65$ & $0.74$ & $1.56$ & $0.70$ & $0.76$ & $0.71$ & $0.88$ \\
p90\_gender (0.02) & Female & $0.44$ & $0.80$ & $0.85$ & $1.57$ & $0.82$ & $0.87$ & $0.82$ & $1.00$ \\
p90\_housewife (0.03) & no & $0.93$ & $0.79$ & $0.84$ & $1.74$ & $0.82$ & $0.86$ & $0.83$ & $0.98$ \\
p90\_race (0.57) & nonwhite & $0.26$ & $0.29$ & $0.47$ & $1.18$ & $0.49$ & $0.35$ & $0.45$ & $0.95$ \\
p90\_sex.worker (0.25) & no & $0.94$ & $0.56$ & $0.66$ & $1.56$ & $0.60$ & $0.67$ & $0.63$ & $1.00$ \\
p90\_sw.client (0.09) & no & $0.93$ & $0.55$ & $0.60$ & $1.53$ & $0.60$ & $0.61$ & $0.64$ & $0.96$ \\
p90\_unemployed (0.13) & no & $0.80$ & $0.79$ & $0.88$ & $1.64$ & $0.84$ & $0.89$ & $0.85$ & $1.09$ \\
pokec\_age (0.45) & 20-24 & $0.37$ & $0.49$ & $0.62$ & $1.39$ & $0.72$ & $0.57$ & $0.75$ & $0.97$ \\
 & 25-29 & $0.14$ & $0.58$ & $0.69$ & $1.74$ & $0.78$ & $0.62$ & $0.82$ & $1.07$ \\
 & 30+ & $0.09$ & $0.26$ & $0.32$ & $0.88$ & $0.84$ & $0.62$ & $0.62$ & $0.70$ \\
 & u20 & $0.40$ & $0.42$ & $0.60$ & $1.31$ & $0.65$ & $0.45$ & $0.70$ & $0.90$ \\
pokec\_alcohol (0.22) & drinker & $0.61$ & $0.58$ & $0.66$ & $1.33$ & $0.64$ & $0.60$ & $0.64$ & $0.93$ \\
pokec\_casualsex (0.04) & conditional & $0.29$ & $0.90$ & $0.96$ & $1.67$ & $0.94$ & $0.92$ & $0.94$ & $1.04$ \\
 & permissive & $0.06$ & $0.87$ & $0.92$ & $1.97$ & $0.92$ & $0.88$ & $0.94$ & $1.08$ \\
 & restrictive & $0.65$ & $0.90$ & $0.96$ & $1.74$ & $0.95$ & $0.92$ & $0.95$ & $1.07$ \\
pokec\_education (0.33) & basic & $0.49$ & $0.49$ & $0.65$ & $1.42$ & $0.63$ & $0.52$ & $0.66$ & $0.97$ \\
 & secondary & $0.41$ & $0.56$ & $0.70$ & $1.47$ & $0.68$ & $0.58$ & $0.71$ & $1.02$ \\
 & tertiary & $0.05$ & $0.49$ & $0.53$ & $1.32$ & $0.86$ & $0.78$ & $0.71$ & $0.91$ \\
 & vocational & $0.05$ & $0.87$ & $0.91$ & $1.99$ & $0.90$ & $0.89$ & $1.00$ & $1.28$ \\
pokec\_education2 (0.43) & basic & $0.49$ & $0.48$ & $0.63$ & $1.32$ & $0.60$ & $0.50$ & $0.61$ & $0.92$ \\
pokec\_gender (0.07) & female & $0.51$ & $0.86$ & $0.88$ & $1.51$ & $0.87$ & $0.82$ & $0.88$ & $1.02$ \\
pokec\_smoking (0.16) & nonsmoker & $0.77$ & $0.73$ & $0.79$ & $1.46$ & $0.78$ & $0.72$ & $0.78$ & $0.94$ \\
polblogs (0.81) & left & $0.48$ & $0.46$ & $0.94$ & $1.57$ & $0.76$ & $0.41$ & $0.77$ & $0.98$ \\
twitch\_DE (-0.25) & non & $0.94$ & $0.91$ & $0.85$ & $1.56$ & $0.84$ & $0.98$ & $0.84$ & $0.93$ \\
twitch\_PTBR (-0.27) & non & $0.85$ & $0.95$ & $0.91$ & $1.66$ & $0.91$ & $1.07$ & $0.86$ & $0.99$ \\
\midrule
\textit{median} &  &  & $0.57$ & $0.69$ & $1.54$ & $0.79$ & $0.65$ & $0.84$ & $1.00$ \\
\bottomrule
\end{tabular}
\end{table}

The effect of the latent layer in the absence of hidden structure cannot be measured on the empirical panel, since a real network always has some hidden structure. On a synthetic proportional-mixing HCG population with
three groups and no bottleneck, generated and scored identically, the
latent bottleneck bootstrap delivers ratios of $1.07$ to $1.09$
against the parametric bootstrap's $1.00$, and the tree bootstrap
inflates to $1.70$ even there. The latent layer adds essentially
nothing when the data show no excess correlation.

\section{Discussion}
\label{sec:discussion}

Uncertainty estimation has been a major challenge for RDS studies. Despite the wide utilization of the study design,
including as a mainstay in standard HIV surveillance activities globally, existing methods for generating confidence
intervals have lagged far behind point estimation in terms of validity.

Indeed, the poor validity of uncertainty estimation was borne out in the simulation study conducted in this paper over a varied collection of nine empirical datasets,
where we found that previously proposed methods understated the uncertainty of RDS estimates with the exception of the tree bootstrap, which overstated it, with a median ratio of 1.54. These errors have real consequences, as
program funding allocation should depend not only on the point estimate of population quantities of interest, but also on how 
much that estimate is to be trusted.

The two new bootstraps developed in this paper are the best calibrated of the methods studied. The parametric HCG bootstrap had a median ratio of estimated standard error over true standard error of 0.84, which is closer to
the ideal calibration of 1.0 compared to any of the previously proposed methods. The latent bottleneck bootstrap, which models correlations induced by deeper structures in the network, had a median ratio of 1.00, with 38 of the 44 cells within 10 percent of calibration. To our knowledge, it is the first RDS uncertainty method shown to be well calibrated across a panel of empirical networks.

The comparison of the two bootstraps suggests the source of the remaining error. Under the HCG model the parametric bootstrap is calibrated across sampling fractions, homophily and seed designs (Section~\ref{sec:hcg-sims}), and on the empirical panel it understates the standard error by a median of 16 percent. The river example of Section~\ref{sec:lbb} shows one structure that produces this pattern, a homophilous context that the outcome does not record, which is a departure from the first-order Markov model on the outcome of the kind documented by \citet{verdery2015}. When the excess correlation it induces is modeled, the median ratio rises from $0.84$ to $1.00$, and the calibration of the latent bottleneck bootstrap shows no trend in the Coleman homophily of the outcome (Figure~\ref{fig:calibration-coleman}). The classical variance, the Salganik bootstrap and the neighborhood bootstrap fall further below calibration as homophily rises.

The latent layer has a small cost where no hidden structure exists. On a synthetic HCG population with proportional mixing, its ratios are $1.07$ to $1.09$, against $1.00$ for the parametric bootstrap (Section~\ref{sec:lbb}). This may suggest its use as a first-line choice for uncertainty estimation.

Several limitations apply. The empirical panel uses neutral recruitment with eight seeds and three coupons at $n = 300$, and calibration on empirical networks under differential recruitment activity, biased seeds or other sample sizes is not measured here. The latent layer is fitted to the excess correlation at tree distances two and three, and a structure whose effect appears only at longer distances is not represented. The HCG and latent bottleneck bootstraps return no interval when the prevalence of a group is not identified, which occurred in about a third of samples on the most homophilous network of the panel. The SS and neighborhood bootstraps are scored against the true standard errors of their own estimators, and their ratios therefore share a meaning with the other columns of Table~\ref{tab:comparator-empirical} but not a denominator. The limitations of the estimators also apply to the bootstraps built on them. Reported degrees contain measurement error \citep{fellows2022, mclaughlin2024}, recruitment may not be random among a recruiter's contacts \citep{tomasgile2011}, and the finite-population branch takes the population size as known \citep{handcock2014popsize, handcock2015biometrics}.

Both bootstraps are implemented in the R package RDS2 (\url{https://github.com/CDCgov/RDS2}), for any fit of the HCG estimator and under any of the seed designs of Section~\ref{sec:seed-hcg}.

\appendix
\section{Convergence of the Base Kernel Iteration}
\label{app:sinkhorn}

In the iteration of Section~\ref{sec:lbb} the weights are recomputed from the
stationary law of $Q$ at each pass, and the convergence theory of Sinkhorn's
algorithm, in which the weights are fixed, does not apply. Two results hold
for the iteration with recomputed weights at every
rate $r < 1$ and for every positive matrix $\Gamma$, which includes every
amplitude vector with $a_z < 1$. With two groups the iteration converges from
every starting point to the unique solution (Theorem~\ref{thm:binary}). With
any number of groups the collapsed kernels of the successive passes, averaged
geometrically, converge to $\hat\theta$ (Theorem~\ref{thm:averaged}). Neither
result requires $\hat\mu$ to be the stationary law of $\hat\theta$. Below,
$\theta$ is a base kernel, $\theta^{(n)}$ is the base kernel after $n$ passes
and $C^{(n)} = C(\theta^{(n)})$.

\subsection*{Two groups}

Let $m = 2$ and let every entry of $\hat\theta$ be
positive. Write $\bar c_z = \Gamma[z, 2] / \Gamma[z, 1]$, $g = (\bar c_1 \bar
c_2)^{1/2}$ and $c_z = \bar c_z / g$, so that $c_1 c_2 = 1$. A positive base
kernel is described by the two numbers
$$
U = g\, \frac{\theta_{12}}{\theta_{11}}, \qquad
V = \frac{\theta_{21}}{g\, \theta_{22}} ,
$$
and every pair of positive numbers $(U, V)$ corresponds to exactly one positive
base kernel. Let $h = 1 - r$ and
$$
M_1 = \hat\mu_1 c_1 + \hat\mu_2 c_2, \qquad
M_2 = \hat\mu_2 c_1 + \hat\mu_1 c_2, \qquad
K = M_1 M_2 = 1 + \hat\mu_1 \hat\mu_2 (c_1 - c_2)^2 ,
$$
and let $\omega_1 = \hat\theta_{12} / \hat\theta_{11}$ and $\omega_2 =
\hat\theta_{21} / \hat\theta_{22}$ be the odds of the target.

\begin{lemma}
\label{lem:map}
With two groups, one pass of the iteration with recomputed weights is $(U^+,
V^+) = F(U, V)$, where
\begin{align*}
F_1(U, V) &= \omega_1\, \frac{(1 + r) M_2 U V + \{M_2^2 + r (K - 1)\} U + V + h M_2}{D} , \\
F_2(U, V) &= \omega_2\, \frac{(1 + r) M_1 U V + \{M_1^2 + r (K - 1)\} V + U + h M_1}{D} , \\
D &= (1 + r) U V + M_2 U + M_1 V + h K .
\end{align*}
\end{lemma}

\begin{proof}
For a recruit with latent group $z$, the probability that the recruit of a
group 1 recruiter is in group 2 is $u_z = q^{(z)}_{12} = c_z U / (1 + c_z
U)$, and the probability that the recruit of a group 2 recruiter is in group 1
is $v_z = q^{(z)}_{21} = V / (c_z + V)$. Let $p = \mu_Q(1)$ and $\xi_z =
\mu_Q(1, z)$. The latent group follows the chain $H$ whatever the groups are,
so its marginal law under $\mu_Q$ is $\hat\mu$. The stationary probability that
a recruit has latent group $z$ and a group 1 recruiter is $r \xi_z + h p
\hat\mu_z$, and the stationarity of $\mu_Q$ at the color $(1, z)$ reads
$$
\xi_z = \hat\mu_z v_z + (1 - u_z - v_z)(r \xi_z + h p \hat\mu_z) .
$$
With $s_z = h + r (u_z + v_z)$ this is $s_z \xi_z = \hat\mu_z \{v_z +
h p (1 - u_z - v_z)\}$. Let
$$
A_0 = \sum_z \frac{\hat\mu_z u_z}{s_z}, \qquad
B_0 = \sum_z \frac{\hat\mu_z v_z}{s_z}, \qquad
E_0 = \sum_z \frac{\hat\mu_z u_z v_z}{s_z} .
$$
Summing over $z$ gives $p = B_0 / (A_0 + B_0)$ and $r \xi_z + h p \hat\mu_z
= \hat\mu_z (r v_z + h p) / s_z$, and therefore
\begin{equation}
C_{12} = \frac{1}{p} \sum_z (r \xi_z + h p \hat\mu_z)\, u_z
       = h A_0 + \frac{r\, E_0}{p}, \qquad
C_{21} = h B_0 + \frac{r\, E_0}{1 - p} .
\tag{A1}
\end{equation}
Let $\lambda_z = h + c_z U + V / c_z + (1 + r) U V$. Then $s_z = c_z \lambda_z
/ \{(1 + c_z U)(c_z + V)\}$, so that $u_z / s_z = U (c_z + V) / \lambda_z$,
$v_z / s_z = V (1 / c_z + U) / \lambda_z$ and $u_z v_z / s_z = U V /
\lambda_z$. Let $W = \hat\mu_1 \lambda_2 + \hat\mu_2 \lambda_1 = (1 + r) U V +
M_2 U + M_1 V + h$. Since $c_1 c_2 = 1$,
$$
A_0 = \frac{U \tilde A}{\lambda_1 \lambda_2}, \qquad
B_0 = \frac{V \tilde B}{\lambda_1 \lambda_2}, \qquad
E_0 = \frac{U V W}{\lambda_1 \lambda_2},
$$
with $\tilde A = (V + M_1) W + (K - 1)(V - U)$ and $\tilde B = (U + M_2) W + (K - 1)(U -
V)$. Substituting into (A1),
$$
C_{12} = \frac{U \{h \tilde A \tilde B + r W (U \tilde A + V \tilde B)\}}{\lambda_1 \lambda_2\, \tilde B},
\qquad
C_{21} = \frac{V \{h \tilde A \tilde B + r W (U \tilde A + V \tilde B)\}}{\lambda_1 \lambda_2\, \tilde A} .
$$
Now $D = W + h (K - 1)$ and $\lambda_1 \lambda_2 = W^2 + (M_1 - M_2)(U - V) W -
(K - 1)(U - V)^2$, and expanding both sides in powers of $W$ gives the identity
$$
h \tilde A \tilde B + r W (U \tilde A + V \tilde B) = \lambda_1 \lambda_2\, D .
$$
Hence $C_{12} = U D / \tilde B$ and $C_{21} = V D / \tilde A$. In the iteration the
normalization of a row cancels from the ratio of its two entries, so $U^+ =
\omega_1 U (1 - C_{12}) / C_{12} = \omega_1 (\tilde B - U D) / D$ and $V^+ =
\omega_2 (\tilde A - V D) / D$. Finally $\tilde B - U D = M_2 W + (K - 1)(U - V) - h (K -
1) U$ and $\tilde A - V D = M_1 W + (K - 1)(V - U) - h (K - 1) V$, which are the
numerators of $F_1$ and $F_2$.
\end{proof}

The stationary law has been eliminated from the map exactly. The weights are
not held fixed in the lemma.

\begin{theorem}[two groups]
\label{thm:binary}
Let $m = 2$, $\Gamma > 0$, $0 \le r < 1$, and let $\hat\mu$ and every entry of
$\hat\theta$ be positive. Then there is exactly one positive base kernel
$\theta^\star$ with $C(\theta^\star) = \hat\theta$, and the iteration with
recomputed weights converges to it from every positive starting kernel.
\end{theorem}

\begin{proof}
If $K = 1$ then $c_1 = c_2 = 1$ and $F$ is the constant $(\omega_1, \omega_2)$,
so let $K > 1$. Let $b_1 = M_1 + r M_2 + (1 + r) U$ and $b_2 = M_2 + r M_1 +
(1 + r) V$. Differentiating the lemma gives
\begin{equation}
\begin{pmatrix}
\omega_1^{-1}\, \partial F_1 / \partial U & \omega_1^{-1}\, \partial F_1 / \partial V \\
\omega_2^{-1}\, \partial F_2 / \partial U & \omega_2^{-1}\, \partial F_2 / \partial V
\end{pmatrix}
= \frac{K - 1}{D^2}
\begin{pmatrix}
(h M_2 + V)\, b_2 & - r U b_1 \\
- r V b_2 & (h M_1 + U)\, b_1
\end{pmatrix} .
\tag{A2}
\end{equation}
The diagonal entries are positive, the other two are not positive, and the
column sums, $(K - 1) h (M_2 + V) b_2 / D^2$ and $(K - 1) h (M_1 + U) b_1 /
D^2$, are positive. Three properties of $F$ follow.

(i) If $U \le U'$ and $V \ge V'$ then $F_1(U, V) \le F_1(U', V')$ and $F_2(U,
V) \ge F_2(U', V')$, by the signs in (A2).

(ii) If $F(w') \ge F(w)$ in both coordinates then $w' \ge w$ in both
coordinates. Indeed, let $\tilde F = (F_1 / \omega_1, F_2 / \omega_2)$. Then
$\tilde F(w') - \tilde F(w) = L (w' - w)$ with $L$ the integral of the matrix
in (A2) along the segment from $w$ to $w'$. The matrix $L$ has
the same signs and positive column sums, so it has the form
$\left(\begin{smallmatrix} e_{11} & - e_{12} \\ - e_{21} & e_{22}
\end{smallmatrix}\right)$ with $e_{11} > e_{21} \ge 0$ and $e_{22} > e_{12} \ge
0$. Its determinant is positive and every entry of its inverse is
nonnegative, so $w' - w = L^{-1} \{\tilde F(w') - \tilde F(w)\} \ge 0$.

(iii) A ratio of two positive combinations of the monomials $U V$, $U$, $V$
and $1$ lies between the smallest and the largest ratio of their coefficients,
so
$$
\frac{\omega_1}{M_1} \le F_1 \le \omega_1 \Big\{ M_2 + \frac{r (K - 1)}{M_2} \Big\},
\qquad
\frac{\omega_2}{M_2} \le F_2 \le \omega_2 \Big\{ M_1 + \frac{r (K - 1)}{M_1} \Big\} ,
$$
and after one pass the iteration remains in a closed rectangle inside the
positive quadrant.

Let $w_n = (U_n, V_n)$ be the iterates and $\eta_n = w_{n+1} - w_n$. Suppose
that for some $n$ the two coordinates of $\eta_n$ have opposite signs, or one
of them is zero. By (i), applied to the pair $w_n$, $w_{n+1}$, the coordinates
of $\eta_{n+1}$ have the same weak signs as those of $\eta_n$, and by
induction so do those of every later step, so each coordinate of $w_n$ is
monotone from that pass on. Otherwise the two coordinates of every $\eta_n$
are both positive or both negative. If $\eta_{n+1} \ge 0$ then $\eta_n \ge
0$ by (ii), and if $\eta_{n+1} \le 0$ then $\eta_n \le 0$ by (ii) with $w$
and $w'$ exchanged, so the common sign is the same at every pass and each
coordinate is monotone from the start. In both cases the coordinates are
monotone and, by (iii), bounded and bounded away from zero, so $w_n$ converges
to a positive limit. By continuity the limit is a fixed point of $F$, where
$C_{12} = \hat\theta_{12}$ and $C_{21} = \hat\theta_{21}$, that is,
$C(\theta) = \hat\theta$.

For uniqueness, let two positive base kernels with coordinates $(U, V)$ and
$(U', V')$ have the same collapsed kernel $C$. The group marginal of $\mu_Q$ is
the stationary law of $C$, so the two have the same $p$ and the same ratio
$A_0 / B_0 = (1 - p) / p$. The function $u_z$ increases with $U$ and
$v_z$ increases with $V$, and with $s = h + r (u + v)$,
$$
\frac{\partial (u / s)}{\partial u} = \frac{h + r v}{s^2} > 0, \qquad
\frac{\partial (v / s)}{\partial u} = - \frac{r v}{s^2} \le 0 ,
$$
with the same statements when $u$ and $v$ are exchanged. So $A_0 / B_0$
strictly increases with $U$ and strictly decreases with $V$, and if the two
kernels differ we may take $U' > U$ and $V' > V$. Then $A_0 + B_0 = \sum_z
\hat\mu_z (u_z + v_z) / \{h + r (u_z + v_z)\}$ is strictly larger at
$(U', V')$ because $h > 0$, and so is $A_0 = (1 - p)(A_0 + B_0)$. Also $E_0$
is strictly larger, since $\partial \{u v / s\} / \partial u = v (h
+ r v) / s^2 > 0$. By (A1), $C_{12}$ is strictly larger at
$(U', V')$, a contradiction.
\end{proof}

The theorem extends to an irreducible $\hat\theta$ with a zero on the
diagonal. Irreducibility requires $\hat\theta_{12} > 0$ and $\hat\theta_{21} >
0$. If $\hat\theta_{11} = 0 < \hat\theta_{22}$, the first row of the base
kernel is $(0, 1)$ after one pass, $u_z = 1$, and the proof of the lemma
with $U \to \infty$ gives the remaining update
$$
V^+ = \omega_2\, \frac{(1 + r) M_1 V + 1}{(1 + r) V + M_2} .
$$
The derivative of $\log V^+$ with respect to $\log V$ is
$$
\frac{(1 + r)(K - 1)\, V}{\{(1 + r) M_1 V + 1\}\{(1 + r) V + M_2\}} ,
$$
which is nonnegative and at most $(K^{1/2} - 1) / (K^{1/2} + 1) < 1$, the
value at $V = (M_2 / M_1)^{1/2} / (1 + r)$. The update is therefore a
contraction of $\log V$, so it has exactly
one positive fixed point and converges to it from every positive start. The
case $\hat\theta_{22} = 0 < \hat\theta_{11}$ is the same with $U^+ =
\omega_1 \{(1 + r) M_2 U + 1\} / \{(1 + r) U + M_1\}$. If both diagonal entries
are zero, $\hat\theta$ and the base kernel after one pass both exchange the two
groups with probability one.

\subsection*{Any number of groups}

Let $m \ge 2$ and let $\hat\theta$ be
irreducible, with zero entries allowed. Let $S_k = \{l : \hat\theta_{k,l} >
0\}$. Every base kernel below has the support of $\hat\theta$, which the
iteration preserves. For positive vectors $x$ and $y$ on the same index set
let
$$
d(x, y) = \max_i \log(x_i / y_i) - \min_i \log(x_i / y_i) ,
$$
which is Hilbert's projective metric. It is zero when $x$ and $y$ are
proportional, it is unchanged when either argument is rescaled, and it
satisfies the triangle inequality. It is applied below to rows restricted to
$S_k$. Let
$$
R_k = \max_z \max_{l, j \in S_k} \frac{\Gamma[z, l]}{\Gamma[z, j]} ,
$$
and let $\bar C^{(n)}$ be the geometric average of the first $n$ collapsed
kernels, normalized by row,
$$
\bar C^{(n)}_{k,l} = \frac{\prod_{i=0}^{n-1} \big(C^{(i)}_{k,l}\big)^{1/n}}
  {\sum_{j \in S_k} \prod_{i=0}^{n-1} \big(C^{(i)}_{k,j}\big)^{1/n}}
\quad (l \in S_k), \qquad \bar C^{(n)}_{k,l} = 0 \quad (l \notin S_k) .
$$

\begin{theorem}[averaged collapsed kernels]
\label{thm:averaged}
Let $\hat\theta$ be irreducible, $\Gamma > 0$, $\hat\mu > 0$ and $0 \le r <
1$, and let $\theta^{(0)}$ have the support of $\hat\theta$. Then for every $n
\ge 1$ and every row $k$,
$$
d\big(\bar C^{(n)}_{k,\cdot}, \hat\theta_{k,\cdot}\big)
 = \frac{1}{n}\, d\big(\theta^{(n)}_{k,\cdot}, \theta^{(0)}_{k,\cdot}\big)
 \le \frac{\log R_k + d\big(\hat\theta_{k,\cdot}, \theta^{(0)}_{k,\cdot}\big)}{n} .
$$
In particular, for the iteration started at $\theta^{(0)} = \hat\theta$,
$$
R_k^{-1/n}\, \hat\theta_{k,l} \le \bar C^{(n)}_{k,l} \le R_k^{1/n}\, \hat\theta_{k,l}
\qquad (l \in S_k) ,
$$
and $\bar C^{(n)} \to \hat\theta$. For the matrix $\Gamma$ of
Section~\ref{sec:lbb}, $R_k \le \max_z [1 + \sqrt{a_z} / \{\hat\mu_z (1 -
\sqrt{a_z})\}]$.
\end{theorem}

\begin{proof}
Since $H > 0$ and $\hat\theta$ is irreducible, $Q$ is irreducible for every
base kernel with the support of $\hat\theta$, so $\mu_Q$ and the weights are
well defined. Fix a row $k$ and a base kernel $\theta$. For $l \in S_k$,
$$
\frac{C(\theta)_{k,l}}{\theta_{k,l}}
 = \sum_{z} \frac{\alpha_{k z}\, \Gamma[z, l]}{\sum_j \theta_{k,j} \Gamma[z, j]} ,
$$
so for $l, j \in S_k$ the ratio $\{C(\theta)_{k,l} / \theta_{k,l}\} /
\{C(\theta)_{k,j} / \theta_{k,j}\}$ is a weighted average over $z$ of the
ratios $\Gamma[z, l] / \Gamma[z, j]$ and lies between $R_k^{-1}$ and $R_k$. The
updated row $\theta^+_{k,\cdot}$ is proportional to $\hat\theta_{k,l}\,
\theta_{k,l} / C(\theta)_{k,l}$, and therefore
\begin{equation}
d\big(\theta^+_{k,\cdot}, \hat\theta_{k,\cdot}\big) \le \log R_k .
\tag{A3}
\end{equation}
This holds for $\theta^{(n)}$ at every $n \ge 1$, whatever the starting point
and whatever the weights. Next, the normalization of a row cancels from the
ratio of two of its entries, so for $l, j \in S_k$
$$
\log \frac{\theta^{(i+1)}_{k,l}}{\theta^{(i+1)}_{k,j}}
 = \log \frac{\theta^{(i)}_{k,l}}{\theta^{(i)}_{k,j}}
 + \log \frac{\hat\theta_{k,l}}{\hat\theta_{k,j}}
 - \log \frac{C^{(i)}_{k,l}}{C^{(i)}_{k,j}} .
$$
Summing over $i = 0, \dots, n - 1$ and dividing by $n$,
$$
\log \frac{\bar C^{(n)}_{k,l} / \bar C^{(n)}_{k,j}}{\hat\theta_{k,l} / \hat\theta_{k,j}}
 = \frac{1}{n} \Big( \log \frac{\theta^{(0)}_{k,l}}{\theta^{(0)}_{k,j}}
   - \log \frac{\theta^{(n)}_{k,l}}{\theta^{(n)}_{k,j}} \Big) ,
$$
and the largest absolute value over $l, j \in S_k$ of each side is the stated
equality. The inequality follows from the triangle inequality for $d$ and
(A3). For two probability vectors $x$ and $y$ on $S_k$, the
average of the ratios $x_l / y_l$ with weights $y_l$ is one, so the smallest
ratio is at most one and the largest is at least one, and $d(x, y) \le \delta$
implies $e^{-\delta} \le x_l / y_l \le e^{\delta}$. With $x = \bar
C^{(n)}_{k,\cdot}$, $y = \hat\theta_{k,\cdot}$ and $\delta = (\log R_k) / n$
this gives the bounds for a start at $\hat\theta$. In row $z$ of the matrix
$\Gamma$ of Section~\ref{sec:lbb} the smallest entry is $1 - \sqrt{a_z}$ and
the largest is $1 - \sqrt{a_z} + \sqrt{a_z} / \hat\mu_z$, which gives the bound
on $R_k$.
\end{proof}

The bound of Theorem~\ref{thm:averaged} does not involve $r$, and its proof
uses only that each $\alpha_{k,\cdot}$ is a probability vector. The same
argument with (A3) shows that every base kernel after the
first pass satisfies $R_k^{-1} \hat\theta_{k,l} \le \theta^{(n)}_{k,l} \le R_k
\hat\theta_{k,l}$. Theorem~\ref{thm:averaged} is a statement about the average
of the collapsed kernels. It does not show that $\theta^{(n)}$ or $C^{(n)}$
converges, and it is consistent with an iteration whose collapsed kernels
oscillate around $\hat\theta$ with errors that cancel in the average. For three
or more groups we have no proof that the iteration with recomputed weights
converges at every amplitude and rate. The weighted divergence $\sum_k
\hat\mu_k\, \mathrm{KL}(\hat\theta_{k,\cdot} \,\|\, C^{(n)}_{k,\cdot})$ is not
monotone along the iteration. It can increase from one pass to the next in an
iteration that converges.

\bibliographystyle{plainnat}
\bibliography{paper2_variance}

\begin{thebibliography}{42}
\providecommand{\natexlab}[1]{#1}
\providecommand{\url}[1]{\texttt{#1}}
\expandafter\ifx\csname urlstyle\endcsname\relax
  \providecommand{\doi}[1]{doi: #1}\else
  \providecommand{\doi}{doi: \begingroup \urlstyle{rm}\Url}\fi

\bibitem[Adamic and Glance(2005)]{adamicglance2005}
Lada~A. Adamic and Natalie Glance.
\newblock The political blogosphere and the 2004 {U.S.} election: Divided they
  blog.
\newblock In \emph{Proceedings of the 3rd International Workshop on Link
  Discovery}, pages 36--43, 2005.
\newblock \doi{10.1145/1134271.1134277}.

\bibitem[Baraff et~al.(2016)Baraff, McCormick, and Raftery]{baraff2016}
Aaron~J. Baraff, Tyler~H. McCormick, and Adrian~E. Raftery.
\newblock Estimating uncertainty in respondent-driven sampling using a tree
  bootstrap method.
\newblock \emph{Proceedings of the National Academy of Sciences}, 113\penalty0
  (51):\penalty0 14668--14673, 2016.
\newblock \doi{10.1073/pnas.1617258113}.

\bibitem[Binder(1983)]{binder1983}
David~A. Binder.
\newblock On the variances of asymptotically normal estimators from complex
  surveys.
\newblock \emph{International Statistical Review}, 51\penalty0 (3):\penalty0
  279--292, 1983.
\newblock \doi{10.2307/1402588}.

\bibitem[Coleman(1958)]{coleman1958}
James~S. Coleman.
\newblock Relational analysis: The study of social organizations with survey
  methods.
\newblock \emph{Human Organization}, 17\penalty0 (4):\penalty0 28--36, 1958.
\newblock \doi{10.17730/humo.17.4.q5604m676260q8n7}.

\bibitem[Fellows(2019)]{fellows2019}
Ian~E. Fellows.
\newblock Respondent-driven sampling and the homophily configuration graph.
\newblock \emph{Statistics in Medicine}, 38\penalty0 (1):\penalty0 131--150,
  2019.
\newblock \doi{10.1002/sim.7973}.

\bibitem[Fellows(2022)]{fellows2022}
Ian~E. Fellows.
\newblock On the robustness of respondent-driven sampling estimators to
  measurement error.
\newblock \emph{Journal of Survey Statistics and Methodology}, 10\penalty0
  (2):\penalty0 377--396, 2022.
\newblock \doi{10.1093/jssam/smab056}.

\bibitem[Fellows(2026)]{fellows2026estimation}
Ian~E. Fellows.
\newblock Methods for improved {RDS} estimation.
\newblock Manuscript in preparation, 2026.

\bibitem[Franklin and Lorenz(1989)]{franklinlorenz1989}
Joel Franklin and Jens Lorenz.
\newblock On the scaling of multidimensional matrices.
\newblock \emph{Linear Algebra and its Applications}, 114--115:\penalty0
  717--735, 1989.
\newblock \doi{10.1016/0024-3795(89)90490-4}.

\bibitem[Gile(2011)]{gile2011}
Krista~J. Gile.
\newblock Improved inference for respondent-driven sampling data with
  application to {HIV} prevalence estimation.
\newblock \emph{Journal of the American Statistical Association}, 106\penalty0
  (493):\penalty0 135--146, 2011.
\newblock \doi{10.1198/jasa.2011.ap09475}.

\bibitem[Gile and Handcock(2010)]{gile2010assessment}
Krista~J. Gile and Mark~S. Handcock.
\newblock Respondent-driven sampling: An assessment of current methodology.
\newblock \emph{Sociological Methodology}, 40\penalty0 (1):\penalty0 285--327,
  2010.
\newblock \doi{10.1111/j.1467-9531.2010.01223.x}.

\bibitem[Goel and Salganik(2010)]{goelsalganik2010}
Sharad Goel and Matthew~J. Salganik.
\newblock Assessing respondent-driven sampling.
\newblock \emph{Proceedings of the National Academy of Sciences}, 107\penalty0
  (15):\penalty0 6743--6747, 2010.
\newblock \doi{10.1073/pnas.1000261107}.

\bibitem[Hall and Presnell(1999)]{hallpresnell1999}
Peter Hall and Brett Presnell.
\newblock Intentionally biased bootstrap methods.
\newblock \emph{Journal of the Royal Statistical Society: Series B (Statistical
  Methodology)}, 61\penalty0 (1):\penalty0 143--158, 1999.
\newblock \doi{10.1111/1467-9868.00168}.

\bibitem[Handcock et~al.(2014)Handcock, Gile, and Mar]{handcock2014popsize}
Mark~S. Handcock, Krista~J. Gile, and Corinne~M. Mar.
\newblock Estimating hidden population size using respondent-driven sampling
  data.
\newblock \emph{Electronic Journal of Statistics}, 8\penalty0 (1):\penalty0
  1491--1521, 2014.
\newblock \doi{10.1214/14-EJS923}.

\bibitem[Handcock et~al.(2015)Handcock, Gile, and Mar]{handcock2015biometrics}
Mark~S. Handcock, Krista~J. Gile, and Corinne~M. Mar.
\newblock Estimating the size of populations at high risk for {HIV} using
  respondent-driven sampling data.
\newblock \emph{Biometrics}, 71\penalty0 (1):\penalty0 258--266, 2015.
\newblock \doi{10.1111/biom.12255}.

\bibitem[Handcock et~al.(2024)Handcock, Fellows, and Gile]{rdspackage}
Mark~S. Handcock, Ian~E. Fellows, and Krista~J. Gile.
\newblock \emph{{RDS}: Respondent-Driven Sampling}, 2024.
\newblock URL \url{https://CRAN.R-project.org/package=RDS}.
\newblock R package version 0.9-10.

\bibitem[Heckathorn(1997)]{heckathorn1997}
Douglas~D. Heckathorn.
\newblock Respondent-driven sampling: A new approach to the study of hidden
  populations.
\newblock \emph{Social Problems}, 44\penalty0 (2):\penalty0 174--199, 1997.
\newblock \doi{10.1525/sp.1997.44.2.03x0221m}.

\bibitem[Heckathorn and Cameron(2017)]{heckathorncameron2017}
Douglas~D. Heckathorn and Christopher~J. Cameron.
\newblock Network sampling: From snowball and multiplicity to respondent-driven
  sampling.
\newblock \emph{Annual Review of Sociology}, 43\penalty0 (1):\penalty0
  101--119, 2017.
\newblock \doi{10.1146/annurev-soc-060116-053556}.

\bibitem[Kish(1965)]{kish1965}
Leslie Kish.
\newblock \emph{Survey Sampling}.
\newblock John Wiley \& Sons, New York, 1965.

\bibitem[Klovdahl et~al.(1994)Klovdahl, Potterat, Woodhouse, Muth, Muth, and
  Darrow]{klovdahl1994}
A.~S. Klovdahl, J.~J. Potterat, D.~E. Woodhouse, J.~B. Muth, S.~Q. Muth, and
  W.~W. Darrow.
\newblock Social networks and infectious disease: The colorado springs study.
\newblock \emph{Social Science \& Medicine}, 38\penalty0 (1):\penalty0 79--88,
  1994.
\newblock \doi{10.1016/0277-9536(94)90302-6}.

\bibitem[Kunegis(2013)]{kunegis2013}
J{\'e}r{\^o}me Kunegis.
\newblock {KONECT}: The {Koblenz} network collection.
\newblock In \emph{Proceedings of the 22nd International Conference on World
  Wide Web Companion}, pages 1343--1350, 2013.
\newblock \doi{10.1145/2487788.2488173}.

\bibitem[Leskovec and Krevl(2014)]{snap}
Jure Leskovec and Andrej Krevl.
\newblock {SNAP} datasets: {Stanford} large network dataset collection.
\newblock \url{http://snap.stanford.edu/data}, 2014.

\bibitem[Lu et~al.(2012)Lu, Bengtsson, Britton, Camitz, Kim, Thorson, and
  Liljeros]{lu2012}
Xin Lu, Linus Bengtsson, Tom Britton, Martin Camitz, Beom~Jun Kim, Anna
  Thorson, and Fredrik Liljeros.
\newblock The sensitivity of respondent-driven sampling.
\newblock \emph{Journal of the Royal Statistical Society, Series A},
  175\penalty0 (1):\penalty0 191--216, 2012.
\newblock \doi{10.1111/j.1467-985X.2011.00711.x}.

\bibitem[Magnani et~al.(2005)Magnani, Sabin, Saidel, and
  Heckathorn]{magnani2005}
Robert Magnani, Keith Sabin, Tobi Saidel, and Douglas Heckathorn.
\newblock Review of sampling hard-to-reach and hidden populations for {HIV}
  surveillance.
\newblock \emph{AIDS}, 19\penalty0 (Suppl 2):\penalty0 S67--S72, 2005.
\newblock \doi{10.1097/01.aids.0000172879.20628.e1}.

\bibitem[Malekinejad et~al.(2008)Malekinejad, Johnston, Kendall, Kerr, Rifkin,
  and Rutherford]{malekinejad2008}
Mohsen Malekinejad, Lisa~Grazina Johnston, Carl Kendall, Ligia Regina
  Franco~Sansigolo Kerr, Marina~Raven Rifkin, and George~W. Rutherford.
\newblock Using respondent-driven sampling methodology for {HIV} biological and
  behavioral surveillance in international settings: A systematic review.
\newblock \emph{AIDS and Behavior}, 12\penalty0 (S1):\penalty0 105--130, 2008.
\newblock \doi{10.1007/s10461-008-9421-1}.

\bibitem[McCallum et~al.(2000)McCallum, Nigam, Rennie, and
  Seymore]{mccallum2000}
Andrew~Kachites McCallum, Kamal Nigam, Jason Rennie, and Kristie Seymore.
\newblock Automating the construction of internet portals with machine
  learning.
\newblock \emph{Information Retrieval}, 3\penalty0 (2):\penalty0 127--163,
  2000.
\newblock \doi{10.1023/A:1009953814988}.

\bibitem[McLaughlin et~al.(2024)McLaughlin, Johnston, Jakupi, Gexha-Bunjaku,
  Deva, and Handcock]{mclaughlin2024}
Katherine~R. McLaughlin, Lisa~G. Johnston, Xhevat Jakupi, Dafina Gexha-Bunjaku,
  Edona Deva, and Mark~S. Handcock.
\newblock Modeling the visibility distribution for respondent-driven sampling
  with application to population size estimation.
\newblock \emph{The Annals of Applied Statistics}, 18\penalty0 (1):\penalty0
  683--703, 2024.
\newblock \doi{10.1214/23-AOAS1807}.

\bibitem[Middleton et~al.(2022)Middleton, Drabble, Krug, Karriker-Jaffe,
  Mericle, Hughes, Iachan, and Trocki]{middleton2022}
Deirdre Middleton, Laurie~A. Drabble, Deborah Krug, Katherine~J.
  Karriker-Jaffe, Amy~A. Mericle, Tonda~L. Hughes, Ronaldo Iachan, and Karen~F.
  Trocki.
\newblock Challenges of virtual {RDS} for recruitment of sexual minority women
  for a behavioral health study.
\newblock \emph{Journal of Survey Statistics and Methodology}, 10\penalty0
  (2):\penalty0 466--488, 2022.
\newblock \doi{10.1093/jssam/smab039}.

\bibitem[Newman(2003)]{newman2003}
M.~E.~J. Newman.
\newblock Mixing patterns in networks.
\newblock \emph{Physical Review E}, 67\penalty0 (2):\penalty0 026126, 2003.
\newblock \doi{10.1103/PhysRevE.67.026126}.

\bibitem[Peixoto(2020)]{netzschleuder}
Tiago~P. Peixoto.
\newblock The {Netzschleuder} network catalogue and repository.
\newblock \url{https://networks.skewed.de}, 2020.

\bibitem[Raymond et~al.(2019)Raymond, Chen, and McFarland]{raymond2019starfish}
H.~Fisher Raymond, Yea-Hung Chen, and Willi McFarland.
\newblock ``{Starfish} sampling'': a novel, hybrid approach to recruiting
  hidden populations.
\newblock \emph{Journal of Urban Health}, 96\penalty0 (1):\penalty0 55--62,
  2019.
\newblock \doi{10.1007/s11524-018-0316-9}.

\bibitem[Rozemberczki and Sarkar(2020)]{rozemberczki2020}
Benedek Rozemberczki and Rik Sarkar.
\newblock Characteristic functions on graphs: Birds of a feather, from
  statistical descriptors to parametric models.
\newblock In \emph{Proceedings of the 29th {ACM} International Conference on
  Information and Knowledge Management}, pages 1325--1334, 2020.
\newblock \doi{10.1145/3340531.3411866}.

\bibitem[Rozemberczki et~al.(2021)Rozemberczki, Allen, and
  Sarkar]{rozemberczki2021}
Benedek Rozemberczki, Carl Allen, and Rik Sarkar.
\newblock Multi-scale attributed node embedding.
\newblock \emph{Journal of Complex Networks}, 9\penalty0 (2):\penalty0 cnab014,
  2021.
\newblock \doi{10.1093/comnet/cnab014}.

\bibitem[Rudolph et~al.(2024)Rudolph, Nance, Bobashev, Brook, Akhtar, Cook,
  Cooper, Friedmann, Frost, Go, Jenkins, Korthuis, Miller, Pho, Ruderman, Seal,
  Stopka, Westergaard, Young, Zule, Tsui, Crane, Whitney, and
  Delaney]{rudolph2024}
Abby~E. Rudolph, Robin~M. Nance, Georgiy Bobashev, Daniel Brook, Wajiha Akhtar,
  Ryan Cook, Hannah~L. Cooper, Peter~D. Friedmann, Simon D.~W. Frost, Vivian~F.
  Go, Wiley~D. Jenkins, Philip~T. Korthuis, William~C. Miller, Mai~T. Pho,
  Stephanie~A. Ruderman, David~W. Seal, Thomas~J. Stopka, Ryan~P. Westergaard,
  April~M. Young, William~A. Zule, Judith~I. Tsui, Heidi~M. Crane, Bridget~M.
  Whitney, and Joseph A.~C. Delaney.
\newblock Evaluation of respondent-driven sampling in seven studies of people
  who use drugs from rural populations: Findings from the rural opioid
  initiative.
\newblock \emph{BMC Medical Research Methodology}, 24\penalty0 (1):\penalty0
  94, 2024.
\newblock \doi{10.1186/s12874-024-02206-5}.

\bibitem[Salganik(2006)]{salganik2006}
Matthew~J. Salganik.
\newblock Variance estimation, design effects, and sample size calculations for
  respondent-driven sampling.
\newblock \emph{Journal of Urban Health}, 83\penalty0 (Suppl 1):\penalty0
  i98--i112, 2006.
\newblock \doi{10.1007/s11524-006-9106-x}.

\bibitem[Salganik and Heckathorn(2004)]{salganikheckathorn2004}
Matthew~J. Salganik and Douglas~D. Heckathorn.
\newblock Sampling and estimation in hidden populations using respondent-driven
  sampling.
\newblock \emph{Sociological Methodology}, 34\penalty0 (1):\penalty0 193--240,
  2004.
\newblock \doi{10.1111/j.0081-1750.2004.00152.x}.

\bibitem[Sinkhorn(1967)]{sinkhorn1967}
Richard Sinkhorn.
\newblock Diagonal equivalence to matrices with prescribed row and column sums.
\newblock \emph{The American Mathematical Monthly}, 74\penalty0 (4):\penalty0
  402--405, 1967.
\newblock \doi{10.2307/2314570}.

\bibitem[Tak{\'a}\v{c} and Z{\'a}bovsk{\'y}(2012)]{takac2012}
{\v L}ubo{\v s} Tak{\'a}\v{c} and Michal Z{\'a}bovsk{\'y}.
\newblock Data analysis in public social networks.
\newblock In \emph{International Scientific Conference and International
  Workshop Present Day Trends of Innovations}, Lomza, Poland, 2012.

\bibitem[Tomas and Gile(2011)]{tomasgile2011}
Amber Tomas and Krista~J. Gile.
\newblock The effect of differential recruitment, non-response and
  non-recruitment on estimators for respondent-driven sampling.
\newblock \emph{Electronic Journal of Statistics}, 5:\penalty0 899--934, 2011.
\newblock \doi{10.1214/11-EJS630}.

\bibitem[Verdery et~al.(2015)Verdery, Mouw, Bauldry, and Mucha]{verdery2015}
Ashton~M. Verdery, Ted Mouw, Shawn Bauldry, and Peter~J. Mucha.
\newblock Network structure and biased variance estimation in respondent driven
  sampling.
\newblock \emph{PLoS ONE}, 10\penalty0 (12):\penalty0 e0145296, 2015.
\newblock \doi{10.1371/journal.pone.0145296}.

\bibitem[Volz and Heckathorn(2008)]{volzheckathorn2008}
Erik Volz and Douglas~D. Heckathorn.
\newblock Probability based estimation theory for respondent driven sampling.
\newblock \emph{Journal of Official Statistics}, 24\penalty0 (1):\penalty0
  79--97, 2008.

\bibitem[Yauck et~al.(2022)Yauck, Moodie, Apelian, Fourmigue, Grace, Hart,
  Lambert, and Cox]{yauck2022}
Mamadou Yauck, Erica E.~M. Moodie, Herak Apelian, Alain Fourmigue, Daniel
  Grace, Trevor~A. Hart, Gilles Lambert, and Joseph Cox.
\newblock Neighborhood bootstrap for respondent-driven sampling.
\newblock \emph{Journal of Survey Statistics and Methodology}, 10\penalty0
  (2):\penalty0 419--438, 2022.
\newblock \doi{10.1093/jssam/smab057}.

\bibitem[Yin et~al.(2017)Yin, Benson, Leskovec, and Gleich]{yin2017}
Hao Yin, Austin~R. Benson, Jure Leskovec, and David~F. Gleich.
\newblock Local higher-order graph clustering.
\newblock In \emph{Proceedings of the 23rd {ACM} {SIGKDD} International
  Conference on Knowledge Discovery and Data Mining}, pages 555--564, 2017.
\newblock \doi{10.1145/3097983.3098069}.

\end{thebibliography}

\end{document}